\documentclass[11pt]{article}
\usepackage[margin=1in]{geometry}
\usepackage{amsmath,amssymb,amsthm,booktabs,enumitem}
\usepackage{url}
\usepackage[hidelinks]{hyperref}
\makeatletter\g@addto@macro\UrlBreaks{\do\_\do\a\do\e\do\i\do\o\do\s\do\t}\makeatother
\newtheorem{theorem}{Theorem}[section]
\newtheorem{lemma}[theorem]{Lemma}
\newtheorem{proposition}[theorem]{Proposition}

\theoremstyle{definition}\newtheorem{definition}[theorem]{Definition}
\theoremstyle{remark}\newtheorem{remark}[theorem]{Remark}
\newcommand{\F}{\mathbb F}
\newcommand{\Z}{\mathbb Z}
\newcommand{\cC}{\mathcal C}
\newcommand{\cE}{\mathcal E}
\newcommand{\cG}{\mathcal G}
\newcommand{\cM}{\mathcal M}
\newcommand{\cQ}{\mathcal Q}
\newcommand{\cA}{\mathcal A}
\newcommand{\cN}{\mathcal N}
\newcommand{\cB}{\mathcal B}
\newcommand{\cCG}{\cC_{\mathrm G}}
\newcommand{\one}{\mathbf 1}
\newcommand{\be}{\mathbf e}
\newcommand{\wt}{\operatorname{wt}}
\newcommand{\supp}{\operatorname{supp}}
\newcommand{\Tr}{\operatorname{Tr}}
\newcommand{\Fix}{F_\sigma}
\newcommand{\Efix}{E_\sigma}
\newcommand{\herm}[2]{\langle #1,#2\rangle_H}
\newcommand{\bt}{\bar\tau}
\DeclareMathOperator{\Aut}{Aut}
\title{The automorphism group of a self-dual [72, 36, 16] code\\ has order at most 2}
\author{
Jae-Hyun Baek \\
Department of Artificial Intelligence and \\
Institute for Mathematical and Data Sciences \\
Sogang University, Seoul, Korea
\and
Jon-Lark Kim\\
Department of Mathematics and\\
Institute for Mathematical and Data Sciences \\
Sogang University, Seoul, Korea
}
\date{December 2026}
\begin{document}
\maketitle

\begin{abstract}
Let $\cC$ be a binary self-dual $[72,36,16]$ code. Such a code is doubly even. We prove that $\cC$ has no automorphism of order $3$
or $5$ and that its automorphism group contains no Klein four group. Together with known results, this shows that the
automorphism group of $\cC$ is trivial or of order $2$. For order $5$ we use the residual code at a codeword of
weight $16$ fixed by the automorphism. The pairs of points in the support of this codeword would give a triangular graph with $1680$ edges as an induced subgraph of a graph
defined by the residual code. We list all $607{,}604$ candidates for the residual code, and none of their graphs
contains this triangular graph. For a Klein four group we describe $\cC$ by a symmetric bilinear form on a self-dual $[36,18,8]$ code,
and a two-stage search finds no such form. For order $3$ we classify the Hermitian self-dual $[24,12,8]$
codes over $\F_4$, of which there are $26{,}924{,}931$ up to monomial equivalence. On the coordinates of each of them
we build the Golay code as a chain of subcodes. Two of the three gluing
conditions exclude every code except the one generated over $\F_4$ by the Golay code, and the third excludes that one. Tomar and,
for order $3$, McGuire have announced these exclusions in recent preprints. Our proofs are independent of theirs.
\end{abstract}



\section{Introduction}

A binary self-dual code is \emph{doubly even} if all its weights are divisible by $4$. Such codes exist exactly for
lengths $n$ divisible by $8$~\cite{HP}, and their minimum distance satisfies $d\le4\lfloor n/24\rfloor+4$~\cite{MS}. Codes
meeting the bound are called extremal. For $n=24$ and $n=48$ the extremal codes are the extended Golay code~\cite{PS} and
the extended quadratic residue code~\cite{HLTP}. For $n=72$, an extremal code is a $[72,36,16]$ code. Sloane~\cite{Sl} asked
in 1973 whether such a code exists, and the question is still open. By a theorem of Rains~\cite[Theorem~5]{Ra}, a self-dual code of length $24m$
and minimum distance $4m+4$ is doubly even. So every binary self-dual $[72,36,16]$ code is extremal. Throughout,
$\cC$ denotes such a code.

A long series of papers restricts the automorphism group of $\cC$. Conway and Pless~\cite{CP} and later
authors~\cite{Pl,PT,HY,Bou,Bou3} restricted the possible prime orders and cycle types of automorphisms. Bouyuklieva,
O'Brien and Willems~\cite{BOW} showed that the group is solvable, and O'Brien and Willems~\cite[Theorem~1]{OW}
restricted its order further. Yorgov~\cite{Yor06}, Yankov~\cite{Yan}, Feulner and Nebe~\cite{FN}, Nebe~\cite{N}, Borello~\cite{Bor6,BorE8},
Borello, Dalla Volta and Nebe~\cite{BDN} and Yorgov and Yorgov~\cite{YY} excluded further groups. The outcome, as
summarised in~\cite[Theorem~6.3]{Bor}, is that $\Aut(\cC)$ is trivial or isomorphic to $C_2$, $C_3$, $C_5$ or
$C_2\times C_2$. We exclude three of these groups and obtain the main result of the paper.

\begin{theorem}\label{thm:main}
Let $\cC$ be a binary self-dual $[72,36,16]$ code. Then $\cC$ has no automorphism of order $3$ or $5$, and $\Aut(\cC)$ contains no Klein four group. Hence $|\Aut(\cC)|\le2$.
\end{theorem}

The recent preprint~\cite{T} of Tomar announces that $\Aut(\cC)$ is trivial. It excludes each of the four groups by
an exhaustive computer search. The three exclusions of Theorem~\ref{thm:main} appear there as~\cite[Theorems~A and~B and
Proposition~3.8]{T}. The recent preprint~\cite{M} of McGuire excludes automorphisms of order $3$. Its proof uses a
classification of the Hermitian self-dual $[24,12,8]$ codes over $\F_4$ and an exhaustive search. The main theorem of~\cite{M} is
stated under assumptions on the correctness of the programs and of their runs~\cite[Theorem~A]{M}. We found our proofs
independently. Remarks~\ref{rem:T5}, \ref{rem:Tklein} and~\ref{rem:T3} compare the methods. Our proofs share no
program with~\cite{T} or~\cite{M}, and they use no result of either. We began this work, including the method for
order $3$, before we knew of~\cite{T}. We completed the search for order $3$ before~\cite{M} appeared. So Theorem~\ref{thm:main} confirms
three of the four exclusions of~\cite{T} and the main theorem of~\cite{M}.

The three proofs reduce each case to a finite problem and then solve it by computer. For order $5$ we work with the
residual code $\cC_S$ of $\cC$ at a codeword $c$ of weight $16$ fixed by the automorphism. The code $\cC_S$ is a doubly-even
$[56,21,16]$ code, and its weight enumerator is uniquely determined (Proposition~\ref{prop:enumerator}). The $120$ pairs of points of the support of $c$ give $120$ cosets of
$\cC_S$ in $\cC_S^\perp$. These cosets must induce the triangular graph $T(16)$, which has $1680$ edges, in a graph defined
by $\cC_S$ alone (Proposition~\ref{prop:clique}). We enumerate all candidates for $\cC_S$ with an automorphism of type
$5$-$(11,1)$. There are $607{,}604$ of them up to equivalence, and none of their graphs has more than $495$ edges.
For a Klein four group, $\cC$ is described by a symmetric bilinear form on one of the $41$ self-dual $[36,18,8]$ codes.
The form is invariant under an involution of that code. The conditions on the form reduce to conditions on the vectors $Ma$ for a
symmetric matrix $M$ of size at most $11$ (Lemma~\ref{lem:rows}). The search finds no such form. For order $3$, $\cC$
is glued from the Golay code and a Hermitian self-dual $[24,12,8]$ code $\widetilde{\cC}$ over $\F_4$. We first classify these codes
$\widetilde{\cC}$ (Proposition~\ref{prop:h24}). We then search for the Golay code on the coordinates of $\widetilde{\cC}$ and build it as a chain
of subcodes along the Steiner system $S(5,8,24)$ (Lemma~\ref{lem:golaychain}). Two of the three gluing conditions
already exclude every $\widetilde{\cC}$ except the code generated over $\F_4$ by the Golay code. The third condition excludes this
code (Theorem~\ref{thm:order3}). Sections~\ref{sec:verify5},
\ref{sec:kleinchecks} and~\ref{sec:result3} describe how we checked each computation. Among other checks, a second
program written separately repeats each search, in full or on a part of the input.

This paper is organised as follows. Section~\ref{sec:notation} contains the preliminaries.
Section~\ref{sec:order5part} proves that no self-dual $[72,36,16]$ code has an automorphism of order $5$ (Theorem~\ref{thm:order5}).
Section~\ref{sec:redklein} proves that the automorphism group of a self-dual $[72,36,16]$ code contains no Klein four group (Theorem~\ref{thm:klein}).
Section~\ref{sec:order3} proves that a self-dual $[72,36,16]$ code has no automorphism of order $3$ (Theorem~\ref{thm:order3}).
Using these results, in Section~\ref{sec:proof} we prove Theorem~\ref{thm:main} and discuss the two remaining cases.

\section{Preliminaries}\label{sec:notation}

We follow the conventions of Huffman and Pless~\cite{HP}. A binary linear code of length $n$, dimension $k$ and
minimum distance $d$ is an $[n,k,d]$ code, and $\cC^\perp$ is the dual for the dot product $x\cdot y$. We write
$\wt(x)$ for the Hamming weight, $\supp(x)$ for the support, $\one_m$ for the all-one vector of length $m$ and $\be_i$
for the $i$-th unit vector. $A_i(\cC)$ is the number of codewords of weight $i$, $W_\cC(x,y)=\sum_iA_i(\cC)x^{n-i}y^i$
the weight enumerator, and $B_i=A_i(\cC^\perp)$ when $\cC$ is clear. For a set $X$ of coordinates, $x_X$ is the
restriction of $x$ to $X$. The code $\cC^X$ is $\cC$ punctured on $X$ (the coordinates in $X$ deleted), and $\cC_X$
is $\cC$ shortened on $X$ (the codewords vanishing on $X$, punctured on $X$). $\cE_m$ is the even-weight code of length
$m$. Over $\F_{16}$, with conjugation $\overline a=a^4$, the Hermitian form is $\herm uw=\sum_iu_i\overline{w_i}$, and
$\widehat{\cC}^{\perp_H}$ is the Hermitian dual of a code $\widehat{\cC}$. We write $\F_4=\{0,1,\omega,\omega^2\}$. A code over $\F_4$ is
Hermitian self-dual if it equals its dual for the form $\sum_iu_iw_i^2$. Monomial equivalence of such codes allows
permutations of the coordinates and multiplication of single coordinates by nonzero scalars. Two binary codes are
equivalent if one is the image of the other under a permutation of the coordinates. We write $\Aut$ for the group of
coordinate permutations that map a code to itself. As in Pless and Sloane~\cite{PS}, $e_8$ is the extended Hamming $[8,4,4]$ code,
$d_{2m}$ the doubly-even code of length $2m$ generated by $1111$ and its shifts by $2,4,\dots$, and
$d_4=\{0000,1111\}$.

Throughout, $\cC$ is a doubly-even self-dual $[72,36,16]$ code. It contains $\one_{72}$, and by Gleason's theorem its
weight enumerator is unique: $A_{16}=249849$, $A_{20}=18106704$, $A_{24}=462962955$, $A_{28}=4397342400$,
$A_{32}=16602715899$, $A_{36}=25756721120$ and $A_{72-i}=A_i$. The other codes in this paper are written as
variants of $\cC$. They are the residual code $\cC_S$ (Section~\ref{sec:residual}), self-dual codes $\cC_{36}$ of length
$36$ (Sections~\ref{sec:inv} and~\ref{sec:redklein}), codes $\widehat{\cC}$ over $\F_{16}$ (Section~\ref{sec:order5part})
and codes $\widetilde{\cC}$ over $\F_4$ (Section~\ref{sec:order3}).

\subsection{The residual code and its dual}\label{sec:residual}

Fix $c\in\cC$ with $\wt(c)=16$. Let $S=\supp(c)$ and let $T$ be its complement, so $|T|=56$. We write a vector $x$
of length $72$ as $(x_S\mid x_T)$. The \emph{residual code} of $\cC$ at $c$ is the shortened code
$\cC_S=\{x_T : x\in\cC,\ x_S=0\}$. The following lemma collects the properties of $\cC_S$ and of its dual that we
use.

\begin{lemma}\label{lem:residual}
Let $\cC$ be a doubly-even self-dual $[72,36,16]$ code and $c\in\cC$ a codeword of weight $16$. Let $S=\supp(c)$, let
$T$ be the complement of $S$, and let $\cC_S$ be the residual code of $\cC$ at $c$. Then the following hold.
\begin{enumerate}[label=(\alph*)]
\item The codewords of $\cC$ supported in $S$ are $0$ and $c$, and $\cC^T=\cE_{16}$.
\item $\cC_S$ is a doubly-even $[56,21,\ge16]$ code containing $\one_{56}$.
\item $\cC_S^\perp=\cC^S$.
\item Let $y\in\cC_S^\perp$ and $x\in\cC$ with $x_T=y$, and put $v=x_S$. Then $(v\mid y)$ and $(v+\one_{16}\mid y)$
  both lie in $\cC$. Hence $\wt(y)\ge16-\min(\wt v,16-\wt v)\ge8$ for every nonzero $y\in\cC_S^\perp$.
\item The space $\cQ:=\cC_S^\perp/\cC_S$ has dimension $14$, and $q(y+\cC_S):=\tfrac12\wt(y)\bmod2$ is a well-defined
  quadratic form on it. The map
  \[
    \varphi\colon\cE_{16}/\langle\one_{16}\rangle\to\cQ,\qquad v\mapsto x_T+\cC_S\quad(x\in\cC,\ x_S=v),
  \]
  is a well-defined isometry onto $\cQ$, where the left side carries the form $\tfrac12\wt(v)\bmod2$.
\end{enumerate}
\end{lemma}

\begin{proof}
(a) Let $x\in\cC$ with $\supp(x)\subseteq S$. Then $\wt(x)\le16$. Since $d(\cC)=16$, either $x=0$ or $\wt(x)=16$.
In the second case $\supp(x)=S=\supp(c)$, so $x=c$. For the second statement, note that $\cC^T=\{x_S:x\in\cC\}$.
By~\cite[Theorem~1.5.7]{HP} its dual in $\F_2^S$ is the code $\cC^\perp$ shortened on $T$, which is
$\{u:(u\mid0)\in\cC\}$ because $\cC^\perp=\cC$. By the first statement this dual is $\langle\one_{16}\rangle$. Hence
$\cC^T=\langle\one_{16}\rangle^\perp=\cE_{16}$.

(b) The map $\cC\to\cC^T$, $x\mapsto x_S$, is linear and onto, and its kernel consists of the codewords $(0\mid r)$
with $r\in\cC_S$. By part (a), $\dim\cC^T=\dim\cE_{16}=15$. Hence $\dim\cC_S=36-15=21$. A word
$r\in\cC_S$ has the same weight as the codeword $(0\mid r)$ of $\cC$. So $\cC_S$ is doubly even and has minimum weight at
least $16$. Finally, $\one_{72}\in\cC$, so $\one_{72}+c=(0\mid\one_{56})$ lies in $\cC$ and $\one_{56}\in\cC_S$.

(c) The dual of a shortened code is the punctured dual code~\cite[Theorem~1.5.7]{HP}. So
$\cC_S^\perp=(\cC^\perp)^S$, and $(\cC^\perp)^S=\cC^S$ because $\cC^\perp=\cC$.

(d) Such an $x$ exists by part (c). We have $(v\mid y)=x\in\cC$. Since $c=(\one_{16}\mid0)$, also $(v+\one_{16}\mid y)=x+c\in\cC$. Now let $y\ne0$.
Then both codewords are nonzero, and $d(\cC)=16$ gives
\[
  \wt(v)+\wt(y)\ge16\qquad\text{and}\qquad16-\wt(v)+\wt(y)\ge16.
\]
Hence $\wt(y)\ge16-\min(\wt v,16-\wt v)$. Since $\min(\wt v,16-\wt v)\le8$, this bound is at least $8$.

(e) We first show that $\cQ$ and $q$ are well defined, then that $\varphi$ is well defined and bijective, and
finally that $\varphi$ preserves the forms.

Since $\cC_S$ is doubly even, it is self-orthogonal, so $\cC_S\subseteq\cC_S^\perp$. By part (b),
$\dim\cC_S^\perp=56-21=35$, so $\dim\cQ=35-21=14$. Since $\one_{56}\in\cC_S$, every word of $\cC_S^\perp$ has even weight.
For $y\in\cC_S^\perp$ and $z\in\cC_S^\perp$ we have
\begin{equation}\label{eq:wtsum}
  \wt(y+z)=\wt(y)+\wt(z)-2|\supp y\cap\supp z|.
\end{equation}
If $z\in\cC_S$, then $|\supp y\cap\supp z|$ is even, since $y\cdot z=0$, and $\wt(z)\equiv0\pmod4$. So
$\wt(y+z)\equiv\wt(y)\pmod4$, and $q$ is well defined on $\cQ$. For arbitrary $y,z\in\cC_S^\perp$,
\eqref{eq:wtsum} gives $q(y+z+\cC_S)=q(y+\cC_S)+q(z+\cC_S)+y\cdot z$. Hence $q$ is a quadratic form, and its bilinear form is induced
by the dot product.

By part (a), $\cC^T=\cE_{16}$. So for every $v\in\cE_{16}$ there is $x\in\cC$ with $x_S=v$, and
$x_T\in\cC^S=\cC_S^\perp$ by part (c). Since $c=(\one_{16}\mid0)$, the codewords $x\in\cC$ with
$x_S\in\{0,\one_{16}\}$ form the code $\langle c\rangle\oplus(0\mid\cC_S)$. So two codewords $x,x'$ with
$x_S+x'_S\in\{0,\one_{16}\}$ satisfy $x_T+x'_T\in\cC_S$. Hence $\varphi$ is well defined, and it is linear.

Let $x\in\cC$ with $x_T\in\cC_S$. Then $(0\mid x_T)\in\cC$, so $x+(0\mid x_T)=(x_S\mid0)$ is a codeword supported in $S$.
By part (a) it is $0$ or $c$. Hence $x_S\in\{0,\one_{16}\}$, and $\varphi$ is injective. Both
$\cE_{16}/\langle\one_{16}\rangle$ and $\cQ$ have dimension $14$, so $\varphi$ is onto $\cQ$.

The form $\tfrac12\wt(v)\bmod2$ is well defined on $\cE_{16}/\langle\one_{16}\rangle$, because
$\tfrac12\wt(v+\one_{16})=8-\tfrac12\wt(v)$. Let $x\in\cC$ with $x_S=v$. Since $\cC$ is doubly even,
$\wt(v)+\wt(x_T)=\wt(x)\equiv0\pmod4$. Both weights are even, because $v\in\cE_{16}$ and $x_T\in\cC_S^\perp$. Hence
$\tfrac12\wt(v)\equiv\tfrac12\wt(x_T)\pmod2$, that is, $\varphi$ preserves the forms.
\end{proof}

\subsection{Automorphisms of odd prime order}\label{sec:huffman}

A permutation of prime order $p$ with $m$ cycles of length $p$ and $m_0$ fixed points is of type $p$-$(m,m_0)$. Let
$\cC'$ be a binary linear code with an automorphism $\sigma$ of odd prime order $p$ and type $p$-$(m,m_0)$, with cycles
$\Omega_1,\dots,\Omega_m$. Let $R=\F_2[x]/(x^p-1)$, $\Phi_p=1+x+\dots+x^{p-1}$, $\varepsilon_0=\Phi_p$ and
$\varepsilon_1=1+\varepsilon_0$ in $R$. Then $R=\F_2\varepsilon_0\oplus R\varepsilon_1$ and
$R\varepsilon_1=(x+1)R\cong\F_2[x]/(\Phi_p)$, a field with $2^{p-1}$ elements when $2$ has order $p-1$ modulo $p$,
as for $p=3$ and $p=5$. Choose $t_i\in\Omega_i$ and identify the unit vector at $t_i\sigma^j$ with $x^j$ in the $i$-th
summand of $R^{m}$. Then the space of all vectors is $R^{m}\oplus\F_2^{m_0}$, where $x$ acts trivially on the last
summand, which corresponds to the fixed points. The automorphism $\sigma$ acts as multiplication by $x$, and $\cC'$ is an $R$-submodule. Following
Huffman~\cite{H}, we write $\cC'=\Fix(\cC')\oplus\Efix(\cC')$. Here $\Fix(\cC')=\cC'\varepsilon_0$ is the subcode of the
words fixed by $\sigma$, and $\Efix(\cC')=\cC'\varepsilon_1$ is the set of codewords with even weight on every cycle and
$0$ at the fixed points. The map $\pi\colon\Fix(\cC')\to\F_2^{m+m_0}$ collapses each cycle to one coordinate.

\subsection{Involutions and symmetric forms}\label{sec:inv}

Vectors of length $72$ are written $(c_1\mid c_2)$ with $c_1,c_2\in\F_2^{36}$, and $\sigma$ is the permutation
$(c_1\mid c_2)\mapsto(c_2\mid c_1)$. A subset of the $36$ positions is identified with its characteristic vector. Let
$\cC_{36}$ be a binary self-dual code of length $36$. Since $\cC_{36}$ is self-dual, all weights in $\cC_{36}$ are even and
$\one_{36}\in\cC_{36}^\perp=\cC_{36}$. For $f,g\in\cC_{36}$ the set $\supp f\cap\supp g$ has even size, so
$f\mapsto\tfrac12\wt(f)\bmod2$ is a linear functional on $\cC_{36}$. We describe a doubly-even self-dual code of length $72$ with a fixed-point-free involution by a symmetric
bilinear form on such a code $\cC_{36}$.

\begin{definition}\label{def:invforms}
Let $\cC_{36}$ be a binary self-dual code of length $36$. We denote by $\cB(\cC_{36})$ the set of symmetric bilinear forms
$\beta\colon\cC_{36}\times\cC_{36}\to\F_2$ with
\begin{equation}\label{eq:de}
  \beta(f,f)+\beta(f,\one_{36})\equiv\tfrac12\wt(f)\pmod2\qquad(f\in\cC_{36}).
\end{equation}
For $\beta\in\cB(\cC_{36})$ we put
\[
  \cC(\beta)=\{(s\mid s+f):\ f\in\cC_{36},\ s\in\F_2^{36},\ s\cdot g=\beta(f,g)\text{ for all }g\in\cC_{36}\}.
\]
For $a\in\F_2^{36}$ let $\gamma_a$ be the symmetric bilinear form $\gamma_a(f,g)=(a\cdot f)(a\cdot g)$ on
$\cC_{36}$.
\end{definition}

The following lemma shows that $\cC(\beta)$ is a doubly-even self-dual code invariant under $\sigma$, and that every
such code that is a free $\F_2\langle\sigma\rangle$-module arises in this way.

\begin{lemma}\label{lem:form}
Let $\sigma$ be the permutation $(c_1\mid c_2)\mapsto(c_2\mid c_1)$ of $\F_2^{72}$, where $c_1,c_2\in\F_2^{36}$.
\begin{enumerate}[label=(\alph*)]
\item Let $\cC_{36}$ be a binary self-dual code of length $36$ and $\beta\in\cB(\cC_{36})$. Then the code $\cC(\beta)$ is doubly
  even and self-dual, $\cC(\beta)\sigma=\cC(\beta)$, and its codewords $(s\mid s+f)$ with $f=0$ are the words
  $(g\mid g)$, $g\in\cC_{36}$.
\item Conversely, let $\cC'$ be a doubly-even self-dual code of length $72$ such that $\cC'\sigma=\cC'$ and $\cC'$ is a free
  $\F_2\langle\sigma\rangle$-module, and let $\cC_{36}=\{c_1+c_2:(c_1\mid c_2)\in\cC'\}$. Then $\cC_{36}=\{s:(s\mid s)\in\cC'\}$,
  $\cC_{36}$ is self-dual, and $d(\cC_{36})\ge\tfrac12d(\cC')$. For $f\in\cC_{36}$ the set $\lambda(f)=\{s:(s\mid s+f)\in\cC'\}$ is a
  coset of $\cC_{36}$, and $\cC'=\cC(\beta)$ for the form $\beta\in\cB(\cC_{36})$ given by $\beta(f,g)=\lambda(f)\cdot g$.
\end{enumerate}
\end{lemma}

\begin{proof}
We prove (b) first. The proof of (a) then uses the same computations in the reverse direction.

(b) For $(c_1\mid c_2)\in\cC'$ the codeword $(c_1\mid c_2)+(c_1\mid c_2)\sigma$ equals $(c_1+c_2\mid c_1+c_2)$. So
$\cC_{36}\subseteq\{s:(s\mid s)\in\cC'\}$, and $(1+\sigma)\cC'$ consists of the words $(f\mid f)$ with $f\in\cC_{36}$. The words
$(s\mid s)$ of $\cC'$ form the fixed code of $\sigma$. Since $\cC'$ is a free $\F_2\langle\sigma\rangle$-module, this
fixed code equals $(1+\sigma)\cC'$. Hence $\cC_{36}=\{s:(s\mid s)\in\cC'\}$. The module $\cC'$ has dimension $36$, so it is
free of rank $18$, and $(1+\sigma)\cC'$ has dimension $18$. Hence $\dim\cC_{36}=18$.

Let $f\in\cC_{36}$ and $(c_1\mid c_2)\in\cC'$. Then $(f\mid f)\in\cC'$. Since $\cC'$ is self-dual,
$0=(f\mid f)\cdot(c_1\mid c_2)=f\cdot(c_1+c_2)$. So $\cC_{36}$ is self-orthogonal, and since $\dim\cC_{36}=18$, it is self-dual.
For $f\ne0$ the codeword $(f\mid f)$ is nonzero and has weight $2\wt(f)$. Hence $d(\cC_{36})\ge\tfrac12d(\cC')$.

Let $f\in\cC_{36}$. By the definition of $\cC_{36}$ there is $(c_1\mid c_2)\in\cC'$ with $c_2=c_1+f$, so $c_1\in\lambda(f)$. Two
words $(s\mid s+f)$ and $(s'\mid s'+f)$ of $\cC'$ differ by $(s+s'\mid s+s')$, so $s+s'\in\cC_{36}$. Conversely, adding
$(g\mid g)$ with $g\in\cC_{36}$ to $(s\mid s+f)$ gives $(s+g\mid s+g+f)$. Hence $\lambda(f)$ is a coset of $\cC_{36}$. Since
$\cC'$ is linear, $\lambda(f)+\lambda(g)=\lambda(f+g)$, that is, $\lambda$ is a linear map from $\cC_{36}$ to
$\F_2^{36}/\cC_{36}$. By the definition of $\cC_{36}$,
\[
  \cC'=\{(s\mid s+f):f\in\cC_{36},\ s\in\lambda(f)\}.
\]

Let $f,g\in\cC_{36}$, $s\in\lambda(f)$ and $s'\in\lambda(g)$. Since $\cC'$ is self-dual,
\begin{equation}\label{eq:formprod}
  0=(s\mid s+f)\cdot(s'\mid s'+g)=s\cdot g+f\cdot s'+f\cdot g.
\end{equation}
Here $f\cdot g=0$, because $\cC_{36}$ is self-dual. Hence $s\cdot g=s'\cdot f$. The value $s\cdot g$ does not depend on the
choice of $s\in\lambda(f)$, because $\lambda(f)$ is a coset of $\cC_{36}$ and $\cC_{36}=\cC_{36}^\perp$. So $\beta(f,g)=\lambda(f)\cdot g$
is well defined, and $\beta(f,g)=\beta(g,f)$. The form $\beta$ is bilinear because $\lambda$ is linear.

Next,
\begin{equation}\label{eq:formwt}
  \wt(s\mid s+f)=2\wt(s)+\wt(f)-2|\supp s\cap\supp f|.
\end{equation}
This weight is divisible by $4$ if and only if $s\cdot\one_{36}+s\cdot f\equiv\tfrac12\wt(f)\pmod2$. For
$s\in\lambda(f)$ we have $s\cdot\one_{36}=\beta(f,\one_{36})$ and $s\cdot f=\beta(f,f)$, since $\one_{36},f\in\cC_{36}$. So
the congruence is~\eqref{eq:de}. Since $\cC'$ is doubly even, $\beta\in\cB(\cC_{36})$.

Finally, let $s_0\in\lambda(f)$. A vector $s$ satisfies $s\cdot g=\beta(f,g)=s_0\cdot g$ for all $g\in\cC_{36}$ if and only
if $s+s_0\in\cC_{36}^\perp=\cC_{36}$, that is, $s\in\lambda(f)$. Hence $\cC'=\cC(\beta)$.

(a) Every linear functional on $\cC_{36}$ has the form $g\mapsto s\cdot g$ for a vector $s\in\F_2^{36}$, and $s$ is unique
modulo $\cC_{36}^\perp=\cC_{36}$. So for each of the $2^{18}$ words $f\in\cC_{36}$ there are exactly $2^{18}$ vectors $s$ with
$(s\mid s+f)\in\cC(\beta)$, and $|\cC(\beta)|=2^{36}$. The set $\cC(\beta)$ is a linear code because $\beta$ is
bilinear. For two of its words $(s\mid s+f)$ and $(s'\mid s'+g)$, the second equality of~\eqref{eq:formprod} gives
$(s\mid s+f)\cdot(s'\mid s'+g)=\beta(f,g)+\beta(g,f)+0=0$, since $\beta$ is symmetric and $\cC_{36}$ is self-dual. So $\cC(\beta)$ is self-orthogonal,
and since $|\cC(\beta)|=2^{36}$, it is self-dual. By~\eqref{eq:formwt} and~\eqref{eq:de}, as in the proof of (b),
all its words have weight divisible by $4$. The image of $(s\mid s+f)$ under $\sigma$ is
$(s+f\mid s)=(s+f\mid(s+f)+f)$, and $(s+f)\cdot g=\beta(f,g)+f\cdot g=\beta(f,g)$ for $g\in\cC_{36}$. Hence
$\cC(\beta)\sigma=\cC(\beta)$. For $f=0$ the condition on $s$ says $s\cdot g=0$ for all $g\in\cC_{36}$, that is,
$s\in\cC_{36}^\perp=\cC_{36}$.
\end{proof}

Different forms can give equivalent codes, as the following remark shows.

\begin{remark}\label{rem:invtransposition}
Let $\cC_{36}$ be a binary self-dual code of length $36$, let $\beta\in\cB(\cC_{36})$, let $1\le i\le36$ and put $a=\be_i$. Then
$\gamma_a(f,g)=f_ig_i$. Since $\gamma_a(f,f)+\gamma_a(f,\one_{36})=f_i+f_i=0$, the form $\beta+\gamma_a$ also
satisfies~\eqref{eq:de}. The code $\cC(\beta+\gamma_a)$ is the image of $\cC(\beta)$ under the transposition of the
coordinates $i$ and $36+i$. Indeed, a vector $(s\mid s+f)$ with $f\in\cC_{36}$ lies in $\cC(\beta+\gamma_a)$ if and
only if $s\cdot g=\beta(f,g)+f_ig_i$ for all $g\in\cC_{36}$. For $f_i=0$ this is the condition for $\cC(\beta)$, and the
transposition fixes $(s\mid s+f)$. For $f_i=1$ it says that $(s+\be_i\mid s+\be_i+f)\in\cC(\beta)$, and this vector
is the image of $(s\mid s+f)$ under the transposition.
\end{remark}

From here on, we assume that $\cC_{36}$ has minimum weight at least $8$. For $c=(s\mid s+f)\in\cC(\beta)$ we write $f(c)=f$ and
$e(c)=\supp(s)\setminus\supp(f)$, and we say that $c$ \emph{lies over} $f$. For $f\in\cC_{36}$ let
$S_f=\{g\in\cC_{36}:\ \supp g\cap\supp f=\emptyset\}$. The following lemma describes the codewords of $\cC(\beta)$ in terms of
$f(c)$ and $e(c)$, and we use it to read off their weights.

\begin{lemma}\label{lem:invcodes}
Let $\cC_{36}$ be a binary self-dual code of length $36$ with minimum weight at least $8$, and let $\beta\in\cB(\cC_{36})$.
\begin{enumerate}[label=(\alph*)]
\item The codewords of $\cC(\beta)$ over $f=0$ are the words $(g\mid g)$, $g\in\cC_{36}$, of weight $0$ or at least $16$.
\item For $c\in\cC(\beta)$ we have $\wt(c)=\wt(f(c))+2|e(c)|$.
\item Let $0\ne f\in\cC_{36}$ with $\wt(f)\le14$, and let $e$ be a set of positions disjoint from $\supp f$. If
  $e\cdot g=\beta(f,g)$ for all $g\in S_f$, there are exactly two codewords $c$ over $f$ with $e(c)=e$, and they are
  exchanged by $\sigma$. If $e\cdot g\ne\beta(f,g)$ for some $g\in S_f$, there is no such codeword.
\end{enumerate}
\end{lemma}

\begin{proof}
(a) By Lemma~\ref{lem:form}(a) the codewords over $f=0$ are the words $(g\mid g)$ with $g\in\cC_{36}$. Such a word has
weight $2\wt(g)$. Since $d(\cC_{36})\ge8$, this weight is $0$ or at least $16$.

(b) Let $c=(s\mid s+f)$. At a position of $\supp f$ exactly one of $s$ and $s+f$ has a one, so these positions
contribute $\wt(f)$ to $\wt(c)$. At the other positions $s$ and $s+f$ agree, so these positions contribute
$2|\supp(s)\setminus\supp(f)|=2|e(c)|$.

(c) We first determine for which $e$ a codeword over $f$ with $e(c)=e$ exists, and then we count these codewords.

The codewords $c=(s\mid s+f)$ with $e(c)=e$ are those with $s=e+t$ for a vector $t$ with $\supp t\subseteq\supp f$.
Put $\ell(g)=\beta(f,g)+e\cdot g$ for $g\in\cC_{36}$. By the definition of $\cC(\beta)$, the vector $(e+t\mid e+t+f)$ lies in
$\cC(\beta)$ if and only if
\begin{equation}\label{eq:tcond}
  t\cdot g=\ell(g)\qquad\text{for all }g\in\cC_{36}.
\end{equation}
If $g\in S_f$, then $t\cdot g=0$, because $\supp t\subseteq\supp f$. So if~\eqref{eq:tcond} has a solution, then
$\ell$ vanishes on $S_f$, that is, $e\cdot g=\beta(f,g)$ for all $g\in S_f$. Conversely, suppose that $\ell$ vanishes
on $S_f$. The set $S_f$ is the kernel of the restriction map $\cC_{36}\to\F_2^{\supp f}$. Hence $\ell$ is the composition of
this restriction with a linear functional on its image. We extend that functional to $\F_2^{\supp f}$. It is then
given by a vector $t$ with $\supp t\subseteq\supp f$, and $t$ satisfies~\eqref{eq:tcond}.

Two solutions of~\eqref{eq:tcond} differ by a vector $t'$ with $t'\cdot g=0$ for all $g\in\cC_{36}$, that is, by a word
$t'\in\cC_{36}^\perp=\cC_{36}$, and $\supp t'\subseteq\supp f$. Conversely, adding such a word to a solution gives a solution.
Suppose that $t'\ne0$ and $t'\ne f$. Then $t'$ and $f+t'$ are nonzero words of $\cC_{36}$ with
$\wt(t')+\wt(f+t')=\wt(f)\le14$. So one of them has weight less than $8$, which contradicts $d(\cC_{36})\ge8$. Hence
$t'\in\{0,f\}$. Both $t'=0$ and $t'=f$ occur, since $f\in\cC_{36}$ and $\supp f\subseteq\supp f$. As $f\ne0$, the equation~\eqref{eq:tcond} has exactly the
two solutions $t$ and $t+f$. Put $s=e+t$. The corresponding codewords are $(s\mid s+f)$ and
$(s+f\mid s)=(s\mid s+f)\sigma$. They are distinct because $f\ne0$, and $\sigma$ exchanges them.
\end{proof}

For the code $\cC$, Lemma~\ref{lem:form}(b) applies to every involution, as follows.

\begin{lemma}\label{lem:invinvol}
Let $\cC$ be a doubly-even self-dual $[72,36,16]$ code and let $\sigma\in\Aut(\cC)$ be an involution. Then $\sigma$
has no fixed points~\cite{Bou}, and $\cC$ is a free $\F_2\langle\sigma\rangle$-module~\cite[Theorem~3.1]{N}. Order
the coordinates so that $\sigma$ exchanges the two halves. Then the code $\cC_{36}=\{c_1+c_2:(c_1\mid c_2)\in\cC\}$ is
self-dual with minimum weight at least $8$, and $\cC=\cC(\beta)$ for a form $\beta\in\cB(\cC_{36})$.
\end{lemma}

\begin{proof}
By~\cite{Bou} the involution $\sigma$ has no fixed points, so it has $36$ cycles of length $2$. After the coordinates
are ordered as in the statement, $\sigma$ is the permutation $(c_1\mid c_2)\mapsto(c_2\mid c_1)$. By~\cite[Theorem~3.1]{N}
the code $\cC$ is a free $\F_2\langle\sigma\rangle$-module. Hence Lemma~\ref{lem:form}(b) applies to $\cC'=\cC$. It
shows that $\cC_{36}$ is self-dual with $d(\cC_{36})\ge\tfrac12d(\cC)=8$ and that $\cC=\cC(\beta)$ for a form $\beta\in\cB(\cC_{36})$.
\end{proof}

\section{Automorphisms of order $5$}\label{sec:order5part}

In this section we prove that $\cC$ has no automorphism of order $5$ (Theorem~\ref{thm:order5}). Throughout, $\cC$ is
a doubly-even self-dual $[72,36,16]$ code, and $c$, $S$, $T$, $\cC_S$, $\cQ$, $q$ and $\varphi$ are as in
Section~\ref{sec:residual}. Sections~\ref{sec:enumeratorR} and~\ref{sec:frame} derive two conditions on the residual
code that do not involve an automorphism. The first fixes its weight enumerator, and the second concerns a graph defined by the code. From
Section~\ref{sec:order5} on, $\sigma$ is an automorphism of $\cC$ of order $5$. We show that the residual code at a
codeword fixed by $\sigma$ has a prescribed structure (Theorem~\ref{thm:reduction}), and in
Sections~\ref{sec:enum}--\ref{sec:result5} we list and check all codes with this structure.

\subsection{The weight enumerator of $\cC_S$}\label{sec:enumeratorR}

Lemma~\ref{lem:residual} restricts the weights of $\cC_S$ and of $\cC_S^\perp$ enough to determine the weight enumerator
of $\cC_S$.

\begin{proposition}\label{prop:enumerator}
Let $\cC$ be a doubly-even self-dual $[72,36,16]$ code, $c\in\cC$ a codeword of weight $16$, and $\cC_S$ the residual
code at $c$. Then the weight enumerator of $\cC_S$ is
\begin{multline*}
  W_{\cC_S}(x,y)=x^{56}+5082\,(x^{40}y^{16}+x^{16}y^{40})+91168\,(x^{36}y^{20}+x^{20}y^{36})\\
  +507045\,(x^{32}y^{24}+x^{24}y^{32})+890560\,x^{28}y^{28}+y^{56}.
\end{multline*}
For the dual code, $B_i=0$ for $0<i<8$, and
\[
  B_8=1155,\qquad B_{10}=34496,\qquad B_{12}=539280,\qquad B_{14}=5480640.
\]
\end{proposition}

\begin{proof}
By Lemma~\ref{lem:residual}(b), $\cC_S$ is doubly even, has minimum weight at least $16$ and contains $\one_{56}$.
Hence $A_i=A_{56-i}$ for all $i$, and $A_i(\cC_S)=0$ unless $i\in\{0,16,20,\dots,40,56\}$. This leaves four unknowns,
$A_{16}$, $A_{20}$, $A_{24}$ and $A_{28}$. They satisfy four linear equations. The first is $\sum_iA_i=2^{21}$. The
other three are the MacWilliams identities for $B_2$, $B_4$ and $B_6$. These three numbers vanish by Lemma~\ref{lem:residual}(d).
The determinant of this system is $2^{36}\neq0$, so the system has a unique solution, and this solution gives the
numbers $A_i$ stated. The MacWilliams transform of $W_{\cC_S}$ then gives the numbers $B_i$. Finally, $B_i=0$ for
$0<i<8$ by Lemma~\ref{lem:residual}(d).
\end{proof}

\subsection{A condition from the pairs of points of $S$}\label{sec:frame}

In this subsection we derive a condition on $\cC_S$ from the $120$ pairs of points of $S$
(Proposition~\ref{prop:clique}). The condition is stated in terms of a set of cosets and a graph, which we define first.

\begin{definition}
Let $\cC_S$ be the residual code of $\cC$ at a codeword of weight $16$, and let $\cQ=\cC_S^\perp/\cC_S$ and $q$ be as in
Lemma~\ref{lem:residual}(e). We write $\cG(\cC_S)$ for the set of cosets $z\in\cQ$ with $q(z)=1$ that contain no
vector of weight $10$, and $\Gamma(\cC_S)$ for the graph on $\cG(\cC_S)$ in which distinct $z,z'$ are adjacent when
$z+z'\in\cG(\cC_S)$.
\end{definition}

A coset with $q=1$ consists of vectors of weight $\equiv2\pmod4$. By Lemma~\ref{lem:residual}(d) none of them has
weight $2$ or $6$. A coset in $\cG(\cC_S)$ also contains no vector of weight $10$. So every vector of such a coset has weight at least $14$.

The isometry $\varphi$ of Lemma~\ref{lem:residual}(e) maps the pairs of points of $S$ into $\cG(\cC_S)$, and this gives
the following condition.

\begin{proposition}\label{prop:clique}
Let $\cC$ be a doubly-even self-dual $[72,36,16]$ code, $c\in\cC$ a codeword of weight $16$ with support $S$, and $\cC_S$
the residual code at $c$, with $\varphi$ as in Lemma~\ref{lem:residual}(e). For distinct $i,j\in S$ put
$z_{ij}=\varphi(\be_i+\be_j)$. Then the $120$ cosets $z_{ij}$ are distinct elements of $\cG(\cC_S)$. In $\Gamma(\cC_S)$
they induce the triangular graph $T(16)$, the line graph of $K_{16}$: $z_{ij}$ and $z_{kl}$ are adjacent exactly when
$|\{i,j\}\cap\{k,l\}|=1$. In particular $|\cG(\cC_S)|\ge120$, $\Gamma(\cC_S)$ contains a clique of size $15$, and
$\Gamma(\cC_S)$ has at least $120\cdot28/2=1680$ edges.
\end{proposition}

\begin{proof}
We first show that the $z_{ij}$ are distinct elements of $\cG(\cC_S)$. Let $y\in z_{ij}$. By the definitions of
$\varphi$ and of $\cC_S$, $\cC$ contains the codeword $(\be_i+\be_j\mid y)$, which is $\be_i+\be_j$ on $S$ and $y$ on
$T$. Since $d(\cC)=16$, we get $\wt(y)\ge14$. So $z_{ij}$ contains no vector of weight $10$. Since $\varphi$ is an isometry and
$\tfrac12\wt(\be_i+\be_j)=1$, we have $q(z_{ij})=1$. Hence $z_{ij}\in\cG(\cC_S)$. Distinct pairs give vectors
$\be_i+\be_j$ that are distinct modulo $\one_{16}$, and $\varphi$ is injective. So the $120$ cosets $z_{ij}$ are
distinct.

Next we determine the edges among them. Two pairs that share a point give $z_{ij}+z_{ik}=\varphi(\be_j+\be_k)=z_{jk}$,
which lies in $\cG(\cC_S)$ by the first part. So these cosets are adjacent. Two disjoint pairs give
$z_{ij}+z_{kl}=\varphi(\be_i+\be_j+\be_k+\be_l)$. Since $\varphi$ is an isometry and $\tfrac12\cdot4$ is even, this
coset has $q=0$. So it is not in $\cG(\cC_S)$, and these cosets are not adjacent. Hence the $z_{ij}$ induce $T(16)$.

Finally, each $z_{ij}$ has $28$ neighbours among the $z_{kl}$, namely the cosets of the pairs that meet $\{i,j\}$ in
one point. So $\Gamma(\cC_S)$ has at least $120\cdot28/2=1680$ edges. For a fixed $i_0\in S$, the $15$ pairs containing $i_0$ meet pairwise in
$i_0$. So their cosets $z_{i_0i}$ form a clique.
\end{proof}

Lemma~\ref{lem:residual}(b) and Proposition~\ref{prop:enumerator} describe $\cC_S$ without reference to $\cC$. We give
the codes with these properties a name.

\begin{definition}\label{def:forced}
We call a binary code a \emph{forced residual code} if it is a doubly-even $[56,21,16]$ code that contains
$\one_{56}$ and has the weight enumerator of Proposition~\ref{prop:enumerator}.
\end{definition}

By the MacWilliams identities, the dual of a forced residual code has the weight distribution of
Proposition~\ref{prop:enumerator}. In particular, it has no words of weight $2$, $4$ or $6$. So $\cQ$, $q$,
$\cG(\cC_S)$ and $\Gamma(\cC_S)$ are defined for every forced residual code $\cC_S$, and equivalent codes have isomorphic
graphs.

\subsection{The fixed codeword and the decomposition}\label{sec:order5}

From now on, $\sigma\in\Aut(\cC)$ has order $5$. In this subsection we choose a codeword $c$ of weight $16$ fixed by
$\sigma$ (Lemma~\ref{lem:fixedword}) and decompose the residual code at $c$ under the action of $\sigma$
(Lemmas~\ref{lem:fixedpart} and~\ref{lem:field}). We start from the known cycle type of $\sigma$.

\begin{theorem}[{Conway--Pless \cite[Theorem~6]{CP}, see also \cite[Proposition~6.1]{Bor}, \cite[\S V.A]{FN}}]
\label{thm:CP5}
Let $\cC$ be a doubly-even self-dual $[72,36,16]$ code and $\sigma\in\Aut(\cC)$ an automorphism of order $5$. Then
$\sigma$ is of type $5$-$(14,2)$.
\end{theorem}

We now choose the codeword at which we take the residual code.

\begin{lemma}\label{lem:fixedword}
Let $\cC$ be a doubly-even self-dual $[72,36,16]$ code and $\sigma\in\Aut(\cC)$ an automorphism of order $5$. Then
$\sigma$ fixes a codeword $c$ of weight $16$, and $\supp(c)$ consists of $3$ cycles of $\sigma$ and one fixed point.
\end{lemma}

\begin{proof}
The group $\langle\sigma\rangle$ has order $5$, so it permutes the codewords of weight $16$ in orbits of size $1$ or
$5$. By Section~\ref{sec:notation}, $A_{16}(\cC)=249849\equiv4\pmod5$. Hence the number of fixed codewords of weight
$16$ is $\equiv4\pmod5$, and in particular it is not zero. Let $c$ be such a codeword. Since $\sigma(c)=c$, the support
of $c$ is a union of $\langle\sigma\rangle$-orbits. By Theorem~\ref{thm:CP5}, these orbits are cycles of length $5$
and at most $2$ fixed points. So $16=5\alpha+\theta$, where $\alpha$ is the number of these cycles and $\theta\le2$ is the number of these fixed points. This forces $\alpha=3$ and $\theta=1$.
\end{proof}

Take $c$ as in Lemma~\ref{lem:fixedword}, and let $\cC_S$ be the residual code at $c$. Since $\sigma$ fixes $c$, it
maps $T$ to itself, and its restriction $\sigma_T$ to $T$ is an automorphism of $\cC_S$. By Theorem~\ref{thm:CP5} and
Lemma~\ref{lem:fixedword}, $\sigma_T$ has $14-3=11$ cycles and $2-1=1$ fixed point, so it is of type $5$-$(11,1)$. We
write $\Omega_1,\dots,\Omega_{11}$ for its cycles and $\infty$ for its fixed point. We apply Section~\ref{sec:huffman}
to $\cC_S$ and $\sigma_T$, with $p=5$. Then $\F_2^T=R^{11}\oplus\F_2$, where the last summand is the coordinate $\infty$.
Moreover, $R\varepsilon_1\cong\F_{16}$, $\cC_S=\Fix(\cC_S)\oplus\Efix(\cC_S)$, and $\pi$ maps $\Fix(\cC_S)$ into $\F_2^{12}$.

The image $\pi(\Fix(\cC_S))$ of the fixed part is a code of length $12$. The next lemma lists the candidates for it.

\begin{lemma}\label{lem:de12}
Up to equivalence there are exactly two doubly-even self-orthogonal $[12,5]$ codes containing $\one_{12}$:
\begin{itemize}[nosep]
\item $e_8\oplus d_4$, in which a coordinate lies in $7$ codewords of weight $4$ if it belongs to $e_8$ and in $1$ if
  it belongs to $d_4$;
\item $d_{12}$, in which every coordinate lies in $5$ codewords of weight $4$.
\end{itemize}
There is no doubly-even self-orthogonal $[12,6]$ code.
\end{lemma}

\begin{proof}
A doubly-even self-orthogonal $[12,6]$ code would be a doubly-even self-dual code of length $12$. No such code
exists, because the length of a doubly-even self-dual code is divisible by $8$~\cite{HP}. This proves the last
assertion.

Let $\cQ_{12}=\one_{12}^\perp/\langle\one_{12}\rangle$. The dot product on $\one_{12}^\perp$ has radical
$\langle\one_{12}\rangle$, and $\tfrac12\wt(\one_{12})=6$ is even. So $\tfrac12\wt\bmod2$ induces a nondegenerate
quadratic form on $\cQ_{12}$, of dimension $10$. The doubly-even self-orthogonal codes of length $12$ that contain $\one_{12}$
are the inverse images of the totally singular subspaces of $\cQ_{12}$. By the last assertion, $\cQ_{12}$ has no totally singular
subspace of dimension $5$, so $\cQ_{12}$ has minus type. Hence the maximal totally singular subspaces of $\cQ_{12}$ have dimension
$4$, and there are $\prod_{i=2}^{5}(2^i+1)=25245$ of them. They correspond to the labelled doubly-even
self-orthogonal $[12,5]$ codes containing $\one_{12}$.

The two codes listed have these properties. In $e_8$ the $14$ words of weight $4$ cover each coordinate
$14\cdot4/8=7$ times, and the only word of weight $4$ in $d_4$ is $\one_4$. In $d_{12}$ the words of weight $4$ are
the $15$ unions of two of six disjoint pairs, so each coordinate lies in $5$ of them. These numbers show that the two
codes are not equivalent, and that an automorphism of $e_8\oplus d_4$ preserves the two components. So
$|\Aut(e_8\oplus d_4)|=1344\cdot24$, where $1344=|\mathrm{AGL}(3,2)|$. An automorphism of $d_{12}$ permutes the six
pairs, so $|\Aut(d_{12})|=2^6\cdot6!$. The two codes account for all the labelled codes:
\[
  \frac{12!}{|\Aut(e_8\oplus d_4)|}+\frac{12!}{|\Aut(d_{12})|}=\frac{12!}{1344\cdot24}+\frac{12!}{2^6\cdot6!}
  =14850+10395=25245.
\]
\end{proof}

The fixed part is now determined by Lemma~\ref{lem:de12} and the weight enumerator of $\cC_S$.

\begin{lemma}\label{lem:fixedpart}
Let $\cC$, $\sigma$ and $c$ be as in Lemma~\ref{lem:fixedword}, let $\cC_S$ be the residual code at $c$, and let
$\sigma_T$, $\Fix(\cC_S)$ and $\pi$ be as above. Then $\pi(\Fix(\cC_S))$ is equivalent to $e_8\oplus d_4$, with $\infty$
in the $e_8$ component. In particular $\dim\Fix(\cC_S)=5$, and $\Fix(\cC_S)$ is obtained from $e_8\oplus d_4$ by
repeating the bit of each cycle five times on that cycle.
\end{lemma}

\begin{proof}
We first show that $\pi(\Fix(\cC_S))$ is doubly even, self-orthogonal and contains $\one_{12}$, then that its
dimension is $5$, and finally which of the two codes of Lemma~\ref{lem:de12} it is.

\medskip\noindent\emph{Step 1: $\pi(\Fix(\cC_S))$ is doubly even, self-orthogonal and contains $\one_{12}$.} A fixed
codeword is constant on cycles. If it covers $\alpha$ cycles and $\theta\in\{0,1\}$ fixed points, its weight is
$5\alpha+\theta$, and the weight of its image under $\pi$ is $\alpha+\theta\equiv5\alpha+\theta\pmod4$. Similarly, the dot
product of two fixed codewords is congruent modulo $2$ to the dot product of their images under $\pi$, because
$5\equiv1\pmod2$. The map $\pi$ is injective, since a fixed vector is determined by its values on the cycles and at
$\infty$. By Lemma~\ref{lem:residual}(b), $\cC_S$ is doubly even and contains $\one_{56}$. Hence $\pi(\Fix(\cC_S))$ is
doubly even and self-orthogonal, and it contains $\one_{12}=\pi(\one_{56})$.

\medskip\noindent\emph{Step 2: $\dim\Fix(\cC_S)=5$.} Let $a=\dim\Fix(\cC_S)$. The codewords outside $\Fix(\cC_S)$ fall into
$\langle\sigma_T\rangle$-orbits of size $5$. So $2^{21}\equiv2^a\pmod5$. Since $2$ has order $4$ modulo $5$, this
means $a\equiv1\pmod4$. By Step~1, $\pi(\Fix(\cC_S))$ is a self-orthogonal code of length $12$, so $a\le6$. Hence
$a\in\{1,5\}$. A fixed codeword of weight
$16$ has $(\alpha,\theta)=(3,1)$. So the fixed codewords of weight $16$ correspond to the weight-$4$ codewords of
$\pi(\Fix(\cC_S))$ through $\infty$. Again by the orbit argument, their number is $\equiv A_{16}(\cC_S)\pmod5$, and
$A_{16}(\cC_S)=5082\equiv2\pmod5$ by Proposition~\ref{prop:enumerator}. If $a=1$, then $\pi(\Fix(\cC_S))=\{0,\one_{12}\}$
has no codeword of weight $4$, contrary to this count. Hence $a=5$.

\medskip\noindent\emph{Step 3: the code is $e_8\oplus d_4$ with $\infty$ in $e_8$.} By Steps~1 and~2 and
Lemma~\ref{lem:de12}, $\pi(\Fix(\cC_S))$ is equivalent to $e_8\oplus d_4$ or to $d_{12}$. By Lemma~\ref{lem:de12}, the number of its codewords
of weight $4$ through $\infty$ is $7$, $1$ or $5$, according as $\infty$ lies in $e_8$, in $d_4$, or the code is
$d_{12}$. By Step~2 this number is $\equiv2\pmod5$. Only $7$ satisfies this.

\medskip\noindent\emph{Conclusion.} By Steps~2 and~3, $\pi(\Fix(\cC_S))$ is equivalent to $e_8\oplus d_4$ with
$\infty$ in the $e_8$ component, and $\dim\Fix(\cC_S)=5$. Repeating the bit of each cycle five times recovers
$\Fix(\cC_S)$ from $\pi(\Fix(\cC_S))$.
\end{proof}

For the part $\Efix(\cC_S)$, we identify $R\varepsilon_1$ with $\F_{16}$ via reduction modulo $\Phi_5$. Then $x\varepsilon_1$
maps to a primitive fifth root of unity $\zeta$. We write $N(a)=a\overline a=a^5\in\F_4$ for the norm of
$a\in\F_{16}$. For $a\in\F_{16}$ we write $\iota(a)\in\F_2^5$ for its representative of even weight. For
$u\in\F_{16}^{11}$, we write $\iota(u)\in\F_2^T$ for the vector that is $\iota(u_i)$ on $\Omega_i$ for each $i$ and
$0$ at $\infty$. Lemma~\ref{lem:field} translates weights and dot products of such vectors into $\F_{16}$.

\begin{lemma}\label{lem:field}
Let $\iota$, $N$ and $\zeta$ be as above, and let $u,w\in\F_{16}^{11}$.
\begin{enumerate}[label=(\alph*)]
\item For $a\neq0$, $\wt(\iota(a))=4$ if $N(a)=1$ (the five powers of $\zeta$) and $\wt(\iota(a))=2$ otherwise.
  Hence $\wt(\iota(u))=2\nu(u)$, where $\nu(u)=\sum_i\nu(u_i)$ and $\nu(a)$ is $0$ if $a=0$, $2$ if $N(a)=1$, and $1$
  otherwise.
\item $\iota(u)\cdot\iota(w)=\Tr_{\F_{16}/\F_2}\herm uw$.
\item Multiplying $u_i$ by $\zeta$ is the cyclic shift of $\iota(u)$ on $\Omega_i$.
\end{enumerate}
\end{lemma}

\begin{proof}
(a) A nonzero vector of length $5$ and even weight has weight $2$ or $4$. The vectors of weight $4$ are
$\Phi_5+x^j$ for $0\le j\le4$. Since $\Phi_5+x^j\equiv x^j\pmod{\Phi_5}$, they represent the elements
$\zeta^j$. These five elements are exactly the solutions of $a^5=1$, that is, of $N(a)=1$. The formula for
$\wt(\iota(u))$ follows by summing over the cycles, since $\iota(u)$ is $0$ at $\infty$.

(b) Both sides are sums over the cycles, so it suffices to treat one cycle. Let $f,g\in R\varepsilon_1$ represent
$a,b\in\F_{16}$. In $R$, the dot product $f\cdot g$ is the constant term of $f(x)g(x^{-1})$. Moreover,
$g(x^{-1})=g(x^4)=g(x)^4$ in characteristic $2$. For $k\in R$, the sum $\sum_{\eta^5=1}k(\eta)$ is the constant term of $k$, because
$\sum_{\eta^5=1}\eta^m=0$ for $5\nmid m$ and $5=1$ in $\F_2$. If $k\in R\varepsilon_1$, then $k(1)=0$. The other
four roots $\zeta,\zeta^2,\zeta^4,\zeta^3$ are the conjugates of $\zeta$ over $\F_2$, so the constant term of $k$ is
$\Tr k(\zeta)$. We apply this to
$k=fg^4$. Since $f(\zeta)=a$ and $g(\zeta)^4=b^4=\overline b$, we get $f\cdot g=\Tr(a\overline b)$.

(c) By the identification above, multiplication by $\zeta$ on $\F_{16}$ corresponds to multiplication by $x$ on
$R\varepsilon_1$. By Section~\ref{sec:huffman}, multiplication by $x$ is the cyclic shift on $\Omega_i$.
\end{proof}

By Section~\ref{sec:huffman}, $\sigma_T$ acts on $\Efix(\cC_S)$ as multiplication by $x$. On $R\varepsilon_1$ this
is multiplication by $x\varepsilon_1$, that is, by $\zeta$, which generates $\F_{16}$ over $\F_2$. So $\Efix(\cC_S)$ is
closed under multiplication by $\F_{16}$. Hence $\Efix(\cC_S)=\iota(\widehat{\cC})$ for an
$\F_{16}$-linear code $\widehat{\cC}\subseteq\F_{16}^{11}$. By Lemmas~\ref{lem:residual}(b) and~\ref{lem:fixedpart}, $\dim_{\F_2}\Efix(\cC_S)=21-5=16$, so
$\dim_{\F_{16}}\widehat{\cC}=4$. Let $u,w\in\widehat{\cC}$ and $\lambda\in\F_{16}$. Since $\cC_S$ is self-orthogonal,
Lemma~\ref{lem:field}(b) gives $\Tr(\lambda\herm uw)=\iota(\lambda u)\cdot\iota(w)=0$. This holds for every
$\lambda$, and the trace form of $\F_{16}/\F_2$ is nondegenerate. So $\herm uw=0$. Thus \emph{$\widehat{\cC}$ is Hermitian
self-orthogonal}, $\widehat{\cC}\subseteq\widehat{\cC}^{\perp_H}$.

For $u\in\F_{16}^{11}$ and $t\in\F_4^\times=\{1,\omega,\omega^2\}$, let $n_t(u)=|\{i:N(u_i)=t\}|$. For $u\in\widehat{\cC}$
we have $\herm uu=\sum_iN(u_i)=n_1+n_\omega\omega+n_{\omega^2}\omega^2=0$. The only $\F_2$-linear relation among $1$,
$\omega$ and $\omega^2$ is $1+\omega+\omega^2=0$. So $n_1\equiv n_\omega\equiv n_{\omega^2}\pmod2$. Since
$\nu(u)=2n_1+n_\omega+n_{\omega^2}$, it follows that $\nu(u)$ is even. Hence $\iota(\widehat{\cC})$ is doubly even, by
Lemma~\ref{lem:field}(a).

By Lemma~\ref{lem:fixedpart}, $\Fix(\cC_S)$ is determined by an \emph{arrangement} $(J,\Pi)$, and we then write
$\Fix(\cC_S)=\Fix(J,\Pi)$. An arrangement consists of the following data:
\begin{itemize}[nosep]
\item a set $J$ of $4$ cycles, which carries $d_4$;
\item a Fano plane $\Pi$ on the remaining set $I$ of $7$ cycles. The weight-$4$ codewords of $e_8$ through $\infty$
  are $\ell\cup\{\infty\}$ for the lines $\ell$ of $\Pi$.
\end{itemize}
There are $\binom{11}4\cdot30=9900$ arrangements. We write $x(B,\theta)$ for the fixed vector that covers the set $B$ of
cycles and has the bit $\theta$ at $\infty$. For a line $\ell$ of $\Pi$ we put $\overline\ell=I\setminus\ell$. The nonzero codewords of
$\Fix(\cC_S)$ are the words $x(\ell,1)$ of weight $16$, the words $x(\overline\ell,0)$ and $x(J,0)$ of weight $20$, the words $x(\ell\cup J,1)$ and
$x(I,1)$ of weight $36$, the words $x(\overline\ell\cup J,0)$ of weight $40$, and $\one_{56}$.

Every codeword of $\cC_S=\Fix(J,\Pi)\oplus\iota(\widehat{\cC})$ has the form $x(B,\theta)+\iota(u)$. Lemma~\ref{lem:field}(a)
gives its weight as follows.

\begin{lemma}\label{lem:mixed}
Let $B$ be a set of cycles, $\theta\in\{0,1\}$ and $u\in\F_{16}^{11}$, and put $\nu_B(u)=\sum_{i\in B}\nu(u_i)$.
Then
\[
  \wt\bigl(x(B,\theta)+\iota(u)\bigr)=\theta+5|B|+2\nu(u)-4\nu_B(u).
\]
\end{lemma}

\begin{proof}
We compute the weight cycle by cycle. On a cycle $\Omega_i$ with $i\in B$, the vector is $11111+\iota(u_i)$. By
Lemma~\ref{lem:field}(a), its weight is $5-2\nu(u_i)$. On a cycle $\Omega_i$ with $i\notin B$, the vector is
$\iota(u_i)$, of weight $2\nu(u_i)$ by Lemma~\ref{lem:field}(a). At $\infty$ the vector is $\theta$. The sum of these
weights is $\theta+5|B|-2\nu_B(u)+2\bigl(\nu(u)-\nu_B(u)\bigr)$, which is the stated value.
\end{proof}

\subsection{The necessary conditions}\label{sec:necessary}

In this subsection we derive one more condition on $\widehat{\cC}$, from the dual code (Lemma~\ref{lem:dual}), and collect all
conditions found so far in Theorem~\ref{thm:reduction}. By Lemma~\ref{lem:residual}(d), the nonzero vectors of
$\cC_S^\perp$ have weight at least $8$. Applied to vectors of the form $\iota(u)$, this restricts the columns of $\widehat{\cC}$.

\begin{lemma}\label{lem:dual}
Let $\cC_S=\Fix(\cC_S)\oplus\iota(\widehat{\cC})$ be as above, and let $\mathbf c_1,\dots,\mathbf c_{11}$ be the columns of a
generator matrix of $\widehat{\cC}$. Then $\iota(\widehat{\cC}^{\perp_H})\subseteq\cC_S^\perp$. Hence $\nu(u)\ge4$ for every nonzero
$u\in\widehat{\cC}^{\perp_H}$, and therefore:
\begin{enumerate}[label=(\roman*)]
\item $\widehat{\cC}$ has no zero column and no two proportional columns;
\item if three distinct columns satisfy $\mathbf c_k=a\mathbf c_i+b\mathbf c_j$, then $1$, $N(a)$ and $N(b)$ are pairwise
  distinct.
\end{enumerate}
\end{lemma}

\begin{proof}
Let $u\in\widehat{\cC}^{\perp_H}$. The vector $\iota(u)$ has even weight on every cycle and is $0$ at $\infty$. A vector of
$\Fix(\cC_S)$ is constant on each cycle, so it is orthogonal to $\iota(u)$. By Lemma~\ref{lem:field}(b), $\iota(u)$ is
also orthogonal to $\iota(\widehat{\cC})$. So $\iota(u)\in\cC_S^\perp$. If $u\neq0$, then $\iota(u)\neq0$. In this case
Lemma~\ref{lem:residual}(d) gives $\wt(\iota(u))\ge8$, that is, $\nu(u)\ge4$ by Lemma~\ref{lem:field}(a). It remains
to derive (i) and (ii) from this bound.

(i) Suppose column $i$ is zero. Then $\be_i\in\widehat{\cC}^{\perp_H}$, and $\nu(\be_i)=2<4$, a contradiction. Suppose next
that $\mathbf c_k=\mu\mathbf c_i$ for some $k\neq i$. Then $\mu\in\F_{16}^\times$, since column $k$ is nonzero. For
$t\in\F_{16}^\times$, let $u$ be the vector with $\overline\mu\,t$ at $i$, $t$ at $k$ and $0$ elsewhere. Its
Hermitian product with a codeword $w$ of $\widehat{\cC}$ is $(\mu w_i+w_k)\overline t=0$, so $u\in\widehat{\cC}^{\perp_H}$. Its two
nonzero entries have norms $N(\mu)N(t)$ and $N(t)$, since $N(\overline\mu)=N(\mu)$. The norm map $N$ maps
$\F_{16}^\times$ onto $\F_4^\times$, which has order $3$. So we can choose $t$ with $N(t)\notin\{1,N(\mu)^{-1}\}$.
Then neither entry of $u$ has norm $1$, so $\nu(u)=2<4$, a contradiction.

(ii) By (i), the columns are nonzero and pairwise non-proportional, so $a\neq0$ and $b\neq0$. For
$t\in\F_{16}^\times$, let $u$ be the vector with $\overline a\,t$, $\overline b\,t$ and $t$ at $i$, $j$ and $k$, and
$0$ elsewhere. As in (i), $u\in\widehat{\cC}^{\perp_H}$, because $a\mathbf c_i+b\mathbf c_j+\mathbf c_k=0$. Its nonzero
entries have norms $N(t)N(a)$, $N(t)N(b)$ and $N(t)$.
Suppose that $1$, $N(a)$ and $N(b)$ are not pairwise distinct. Then they take at most two values in $\F_4^\times$. So
we can choose $t$ with $N(t)\notin\{1,N(a)^{-1},N(b)^{-1}\}$. For this $t$, none of the three norms is $1$, so
$\nu(u)=3<4$, a contradiction.
\end{proof}

Sections~\ref{sec:order5} and~\ref{sec:necessary} together give the following reduction. It replaces the code $\cC$
by a pair consisting of an arrangement and a short code over $\F_{16}$.

\begin{theorem}\label{thm:reduction}
Let $\cC$ be a doubly-even self-dual $[72,36,16]$ code with an automorphism $\sigma$ of order $5$. Then there is a
codeword $c$ of weight $16$, fixed by $\sigma$, with the following property. Let $S=\supp(c)$, let $T$ be its complement,
and let $\sigma_T$ be the restriction of $\sigma$ to $T$. Identify $T$ with $\{1,\dots,11\}\times\Z/5\cup\{\infty\}$ so
that $\sigma_T$ is the simultaneous rotation. Then
$\cC_S=\Fix(J,\Pi)\oplus\iota(\widehat{\cC})$ for an arrangement $(J,\Pi)$ and a code
$\widehat{\cC}\subseteq\F_{16}^{11}$ such that:
\begin{enumerate}[label=(N\arabic*)]
\item $\widehat{\cC}$ is a $4$-dimensional Hermitian self-orthogonal code;
\item $8\le\nu(u)\le20$ for every nonzero $u\in\widehat{\cC}$;
\item $\widehat{\cC}$ has no zero column and no two proportional columns, and every dependent triple of columns satisfies
  Lemma~\ref{lem:dual}(ii);
\item $\theta+5|B|+2\nu(u)-4\nu_B(u)\ge16$ for every nonzero $x(B,\theta)\in\Fix(J,\Pi)$ and every $u\in\widehat{\cC}$ (with
  (N2), this says $d(\cC_S)\ge16$);
\item $W_{\cC_S}$ is the enumerator of Proposition~\ref{prop:enumerator};
\item $\Gamma(\cC_S)$ contains $T(16)$ as an induced subgraph. In particular $|\cG(\cC_S)|\ge120$ and $\Gamma(\cC_S)$ has at
  least $1680$ edges.
\end{enumerate}
\end{theorem}

\begin{proof}
Let $c$ be the codeword of Lemma~\ref{lem:fixedword}. We check the form of $\cC_S$ and the six conditions in turn.

By Lemma~\ref{lem:fixedpart}, there is an arrangement $(J,\Pi)$ with $\Fix(\cC_S)=\Fix(J,\Pi)$. By the discussion after
Lemma~\ref{lem:field}, $\Efix(\cC_S)=\iota(\widehat{\cC})$ for a $4$-dimensional Hermitian self-orthogonal code $\widehat{\cC}$. This gives
the form of $\cC_S$ and (N1).

For (N2), let $u\in\widehat{\cC}$ be nonzero. Then $\iota(u)$ is a nonzero codeword of $\cC_S$. Since $d(\cC_S)\ge16$ by
Lemma~\ref{lem:residual}(b), Lemma~\ref{lem:field}(a) gives $2\nu(u)\ge16$, so $\nu(u)\ge8$. Moreover,
$\one_{56}+\iota(u)\in\cC_S$ is nonzero, because $\iota(u)$ is $0$ at $\infty$. Its weight is $56-2\nu(u)$. So
$56-2\nu(u)\ge16$, that is, $\nu(u)\le20$.

Condition (N3) is Lemma~\ref{lem:dual}. For (N4), let $x(B,\theta)\ne0$ and $u\in\widehat{\cC}$. Since the sum
$\Fix(J,\Pi)\oplus\iota(\widehat{\cC})$ is direct, $x(B,\theta)+\iota(u)$ is a nonzero codeword of $\cC_S$. So its weight is at
least $16$, and Lemma~\ref{lem:mixed} gives the inequality. Condition (N5) is
Proposition~\ref{prop:enumerator}, and (N6) is Proposition~\ref{prop:clique}.
\end{proof}

Theorem~\ref{thm:reduction} produces a pair $(\widehat{\cC},(J,\Pi))$, and many pairs give equivalent codes $\cC_S$. The
following group describes the equivalences that we use to reduce the enumeration.

\begin{remark}[Equivalences]\label{rem:equiv}
Let $\cM_n$ be the group of permutations of the $5n$ binary coordinates of $n$ cycles generated by three kinds of
maps:
\begin{itemize}[nosep]
\item the permutations of the cycles;
\item the rotations inside single cycles, each of which multiplies one coordinate of $\widehat{\cC}$ by $\zeta$;
\item the simultaneous map $t_i\sigma^j\mapsto t_i\sigma^{2j}$, which applies $a\mapsto a^2$ to every coordinate.
\end{itemize}
Then $|\cM_n|=4\cdot5^n\cdot n!$. Let $g\in\cM_{11}$, extended to $T$ by fixing $\infty$. Then $g$ normalises
$\langle\sigma_T\rangle$, so it maps fixed vectors to fixed vectors and $\Efix$-parts to $\Efix$-parts. Hence $g$
maps $\Fix(J,\Pi)\oplus\iota(\widehat{\cC})$ to $\Fix(J',\Pi')\oplus\iota(g\widehat{\cC})$ for some arrangement $(J',\Pi')$. Here
$g\widehat{\cC}$ is the image of $\widehat{\cC}$ under the map induced on $\F_{16}^{11}$. After a permutation of the coordinates, this
map is $u_i\mapsto\lambda_iu_i^{2^h}$, with $N(\lambda_i)=1$ for all $i$ and one exponent $h$. It preserves
dimension, and it maps Hermitian products to their $2^h$-th powers. It preserves $\nu$, since
$N(\lambda_iu_i^{2^h})=N(u_i)^{2^h}$ and squaring fixes $1$ in $\F_4$. It maps zero columns to zero columns and
proportional columns to proportional columns. A relation $\mathbf c_k=a\mathbf c_i+b\mathbf c_j$ becomes a relation
with coefficients $(\lambda_k/\lambda_i)a^{2^h}$ and $(\lambda_k/\lambda_j)b^{2^h}$, of norms $N(a)^{2^h}$ and
$N(b)^{2^h}$. Squaring is injective on $\F_4^\times$ and fixes $1$. So $g$ preserves (N1)--(N3). Since $g$ permutes coordinates, it preserves weights and
maps the codewords with nonzero fixed part to codewords with nonzero fixed part. So $g$ preserves (N4). Conditions
(N5) and (N6) depend only on the equivalence class of the binary code $\cC_S$. Therefore it suffices to take $\widehat{\cC}$ up to
$\cM_{11}$ and to try all $9900$ arrangements for each representative.
\end{remark}

\subsection{The enumeration}\label{sec:enum}

In this subsection we list pairs $(\widehat{\cC},(J,\Pi))$ that satisfy (N1)--(N5), so that every equivalence class of such
pairs is represented. We build $\widehat{\cC}$ by
adding one coordinate and one dimension at a time (Lemmas~\ref{lem:border} and~\ref{lem:chain}). We remove
equivalent codes by an orderly test (Lemma~\ref{lem:orderly}) and by a rotation reduction at the last level
(Lemma~\ref{lem:rot}).

We call a code $\widehat{\cC}\subseteq\F_{16}^n$ with $n\le11$ \emph{admissible} if it is Hermitian self-orthogonal,
$\nu(u)\ge8$ for every nonzero $u\in\widehat{\cC}$, and, if $n=11$, also $\nu(u)\le20$ for every $u\in\widehat{\cC}$. For a coordinate
$i$, $\widehat{\cC}_{\{i\}}$ denotes the code shortened on $\{i\}$. Its codewords are the codewords of $\widehat{\cC}$ that are $0$ at $i$, with coordinate $i$
deleted. So shortening on one coordinate preserves Hermitian self-orthogonality and the bound $\nu(u)\ge8$. Since the
shortened code has length at most $10$, shortening also preserves admissibility.

Every Hermitian self-orthogonal code with a nonzero column is obtained from its shortening on that column by adding
one vector, as follows.

\begin{lemma}\label{lem:border}
Let $\widehat{\cC}\subseteq\F_{16}^{n+1}$ be a Hermitian self-orthogonal code of dimension $k$ whose last column is nonzero,
and let $\widehat{\cC}'=\widehat{\cC}_{\{n+1\}}$. Then $\dim\widehat{\cC}'=k-1$, and $\widehat{\cC}=\langle(\widehat{\cC}'\mid0),(v\mid1)\rangle$ for some
$v\in\widehat{\cC}'^{\perp_H}$ with $\herm vv=1$. This $v$ is unique modulo $\widehat{\cC}'$. Conversely, for every such $v$ the code on
the right is Hermitian self-orthogonal of dimension $k$, and its shortening on the last coordinate is $\widehat{\cC}'$.
\end{lemma}

\begin{proof}
The last coordinate is a linear form on $\widehat{\cC}$. It is nonzero, because the last column is nonzero. Its kernel is
$(\widehat{\cC}'\mid0)$, so $\dim\widehat{\cC}'=k-1$. Choose $y\in\widehat{\cC}$ with $y_{n+1}=1$, and write $y=(v\mid1)$. Then
$\widehat{\cC}=\langle(\widehat{\cC}'\mid0),y\rangle$. Since $\widehat{\cC}$ is Hermitian self-orthogonal, $y$ is Hermitian orthogonal to
$(\widehat{\cC}'\mid0)$, that is, $v\in\widehat{\cC}'^{\perp_H}$. Moreover, $0=\herm yy=\herm vv+1$, so $\herm vv=1$. Two choices of $y$
differ by an element of $(\widehat{\cC}'\mid0)$, so $v$ is unique modulo $\widehat{\cC}'$.

Conversely, let $v\in\widehat{\cC}'^{\perp_H}$ with $\herm vv=1$. Then $(v\mid1)$ is Hermitian orthogonal to $(\widehat{\cC}'\mid0)$ and
to itself, and $\widehat{\cC}'$ is Hermitian self-orthogonal. So the code $\langle(\widehat{\cC}'\mid0),(v\mid1)\rangle$ is Hermitian
self-orthogonal. A word of this code has last coordinate $0$ exactly when its coefficient of $(v\mid1)$ is $0$. So
the shortening of this code on the last coordinate is $\widehat{\cC}'$, and the code has dimension $\dim\widehat{\cC}'+1=k$.
\end{proof}

We call the code $\langle(\widehat{\cC}'\mid0),(v\mid1)\rangle$ a \emph{border} over $\widehat{\cC}'$. The next lemma shows that every
code $\widehat{\cC}$ of Theorem~\ref{thm:reduction} is reached by three borders.

\begin{lemma}\label{lem:chain}
Let $\widehat{\cC}\subseteq\F_{16}^{11}$ satisfy (N1)--(N3) of Theorem~\ref{thm:reduction}, and let $b$ be any coordinate.
Then $\widehat{\cC}_{\{b\}}$ is an admissible $[10,3]$ code without zero columns. Every admissible $[n+1,j+1]$ code with
$j\ge0$ is a border over its shortening on any coordinate where its column is nonzero. Consequently every such $\widehat{\cC}$
arises by three borders, $[8,1]\to[9,2]\to[10,3]\to[11,4]$, from an admissible code of length $8$ and dimension $1$.
\end{lemma}

\begin{proof}
We first show that $\widehat{\cC}_{\{b\}}$ is an admissible $[10,3]$ code. By (N3), column $b$ of $\widehat{\cC}$ is nonzero, so
$\dim\widehat{\cC}_{\{b\}}=3$ by Lemma~\ref{lem:border}. By (N1) and (N2), $\widehat{\cC}$ is admissible. Since shortening preserves
admissibility, so is $\widehat{\cC}_{\{b\}}$.

Next we show that $\widehat{\cC}_{\{b\}}$ has no zero column. Suppose column $i$ of $\widehat{\cC}_{\{b\}}$ is zero. Then $u_i=0$ for all
$u\in\widehat{\cC}$ with $u_b=0$. So the $i$-th coordinate function on $\widehat{\cC}$ vanishes on the kernel of the $b$-th, and hence
is a multiple of it. Therefore column $i$ of $\widehat{\cC}$ is zero or proportional to column $b$, which (N3) excludes.

The second assertion follows from Lemma~\ref{lem:border}, applied after moving the chosen coordinate to the last
position, and from the fact that shortening preserves admissibility. For the last assertion, we apply the second
assertion three times. In the first step we shorten $\widehat{\cC}$ on $b$. In the next two steps we shorten on any coordinate whose column is nonzero, which exists
because the codes have positive dimension.
\end{proof}

Level $j\in\{1,2,3\}$ of the enumeration is a list of representatives of the $\cM_{7+j}$-classes of admissible
$[7+j,j]$ codes. At level $3$ only codes without zero columns are kept. Level $1$ is listed directly by the norm
pattern $(n_1,n_\omega,n_{\omega^2})$. Hermitian self-orthogonality means $n_1\equiv n_\omega\equiv n_{\omega^2}\pmod2$,
and $\nu\ge8$ for all scalar multiples means $n_1+n_\omega+n_{\omega^2}+\min(n_1,n_\omega,n_{\omega^2})\ge8$. Level $j+1$ is obtained from level $j$ by all
borders. A border is kept if it passes the orderly test below, and is then reduced to a canonical form. The canonical
form is computed with nauty~\cite{McK}. We use a graph whose vertices are the $5n$ binary coordinates and the binary images of the codewords in the smallest $\nu$-layers that span the code. The graph has a directed $5$-cycle on
each cycle. Its automorphisms
are exactly the elements that fix the code in the subgroup of $\cM_n$ generated by the first two kinds of maps in Remark~\ref{rem:equiv}. The Frobenius map is handled by
taking the minimum of the canonical forms of the Frobenius images.

For a coordinate $b$, let $h_b(\widehat{\cC})$ be the vector of counts of nonzero codewords $u\in\widehat{\cC}$ with given pair
$(\nu(u),\nu(u_b))$, the pairs taken in a fixed order. At the last level only the $u$ with $\nu(u)\le12$ are counted.
Since $\nu(\zeta a)=\nu(a)=\nu(a^2)$, we have $h_{g(b)}(g\widehat{\cC})=h_b(\widehat{\cC})$ for every $g\in\cM_n$. A border whose new
coordinate is $b_0$ \emph{passes the orderly test} if $h_{b_0}\le h_b$ in the lexicographic order, for every
coordinate $b$ with a nonzero column.

\begin{lemma}\label{lem:orderly}
Let $j\in\{1,2,3\}$, and assume that the stored list of level $j$ contains a representative of every class of level
$j$. Let $\widehat{\cC}$ be an admissible $[8+j,j+1]$ code. If $j=2$, assume that $\widehat{\cC}$ has no zero column. If $j=3$, assume
that $\widehat{\cC}$ satisfies (N3). Then $\widehat{\cC}$ is $\cM_{8+j}$-equivalent to a border over a stored
representative of level $j$, and this border passes the orderly test.
\end{lemma}

\begin{proof}
Choose a coordinate $b$ with nonzero column for which $h_b(\widehat{\cC})$ is minimal. By Lemma~\ref{lem:chain}, $\widehat{\cC}$ is a
border over $\widehat{\cC}_{\{b\}}$, and $\widehat{\cC}_{\{b\}}$ is admissible. If $j=3$, then $\widehat{\cC}_{\{b\}}$ has no zero column, again by
Lemma~\ref{lem:chain}. So $\widehat{\cC}_{\{b\}}$ is a code of level $j$, and by assumption it is $\cM_{7+j}$-equivalent to a
stored representative. We extend such an equivalence to an element $g$ of $\cM_{8+j}$ that sends $b$ to the new
position, with the same power of the Frobenius map. Then $g\widehat{\cC}$ has a nonzero last column, and its shortening on the last coordinate is the representative. By
Lemma~\ref{lem:border}, $g\widehat{\cC}$ is a border over the representative. Since $h_{g(b)}(g\widehat{\cC})=h_b(\widehat{\cC})$ for every $g\in\cM_{8+j}$, the new
coordinate of $g\widehat{\cC}$ has the minimal vector of counts, so $g\widehat{\cC}$ passes the orderly test.
\end{proof}

At the last level a second reduction uses the rotations of the new cycle.

\begin{lemma}\label{lem:rot}
Let $\widehat{\cC}'$ be an admissible $[10,3]$ code without zero columns, and let $v\in\widehat{\cC}'^{\perp_H}$ with $\herm vv=1$, as in
Lemma~\ref{lem:border}. Multiplying the last coordinate by $\zeta$ maps $\langle(\widehat{\cC}'\mid0),(v\mid1)\rangle$ to
$\langle(\widehat{\cC}'\mid0),(\zeta^{-1}v\mid1)\rangle$. The map $v\mapsto\zeta v$ on
$\{v\in\widehat{\cC}'^{\perp_H}/\widehat{\cC}' : \herm vv=1\}$ has no fixed points.
\end{lemma}

\begin{proof}
Multiplying the last coordinate by $\zeta$ maps $(v\mid1)$ to $(v\mid\zeta)=\zeta(\zeta^{-1}v\mid1)$ and fixes
$(\widehat{\cC}'\mid0)$. The map $v\mapsto\zeta v$ is well defined on
$\widehat{\cC}'^{\perp_H}/\widehat{\cC}'$, and it preserves $\herm vv$ because $N(\zeta)=1$. Suppose that $\zeta v\equiv v$ modulo
$\widehat{\cC}'$. Then $(\zeta+1)v\in\widehat{\cC}'$. Since $\zeta+1\neq0$, we get $v\in\widehat{\cC}'$. As $\widehat{\cC}'$ is Hermitian self-orthogonal,
$\herm vv=0$, which contradicts $\herm vv=1$.
\end{proof}

The rotation of a cycle fixes every arrangement, because fixed vectors are constant on cycles. So at the last level it
suffices to keep one $v$ in each orbit of $\langle\zeta\rangle$. For each level-$3$ representative $\widehat{\cC}'$, the last
level runs over the $16^4$ classes $v$ of $\widehat{\cC}'^{\perp_H}$ modulo $\widehat{\cC}'$. It keeps those with $\herm vv=1$. There are
$4^7-4^3=16320$ of them for every $\widehat{\cC}'$. We apply the rotation reduction, (N2) and the orderly test, and then (N3).
For each remaining border we test (N4) on all $9900$ arrangements. For each surviving pair we compute the weights of
all $2^{21}$ codewords of $\cC_S$, which decides (N5). We call a pair $(\widehat{\cC},(J,\Pi))$ that satisfies (N1)--(N5) a
\emph{forced pair}. Finally, we evaluate (N6) for every
forced pair. We find $\cG(\cC_S)$ by listing the vectors of weight $10$ of $\cC_S^\perp$ as sums of two vectors of weight
$5$ with disjoint supports and equal syndromes. Each such vector arises from $\binom{10}{5}/2=126$ unordered pairs, and
this also gives
$B_{10}=34496$ as a check. We find the clique number of $\Gamma(\cC_S)$ by exhaustive search. The counts are as
follows.
\begin{center}
\begin{tabular}{p{0.62\textwidth}r}
\toprule
level $1$ classes ($[8,1]$) & $7$\\
level $2$ classes ($[9,2]$) & $934$\\
level $3$ classes ($[10,3]$, no zero column) & $2{,}003{,}738$\\
last level: vectors $v$ with $\herm vv=1$, one per $\langle\zeta\rangle$-orbit & $6{,}540{,}200{,}832$\\
\quad admissible & $4{,}313{,}290{,}671$\\
\quad passing the orderly test & $382{,}290{,}654$\\
\quad satisfying (N3) & $298{,}179{,}393$\\
pairs $(\widehat{\cC},(J,\Pi))$ satisfying (N1)--(N4) & $1{,}487{,}145$\\
forced pairs, satisfying (N5) & $610{,}782$\\
\bottomrule
\end{tabular}
\end{center}

\subsection{Verification}\label{sec:verify5}

We first check the lists of levels $1$--$3$ by counting labelled codes in two ways. For a class $X$ at level $j$ let
$s(X)$ be its stabiliser order in $\cM_{7+j}$. It is the order of the nauty automorphism group times the number of
Frobenius powers that map $X$ to a code with the same nauty canonical form. The class then contains
$|\cM_{7+j}|/s(X)$ labelled codes. We counted the number of all labelled admissible codes a second time. At level $1$
we counted them directly from the norm patterns. At levels $2$ and $3$ we used Lemma~\ref{lem:border}. For each labelled code $\widehat{\cC}'$ of the previous level, this lemma puts the
labelled borders over $\widehat{\cC}'$ in bijection with the classes $v+\widehat{\cC}'$ in $\widehat{\cC}'^{\perp_H}/\widehat{\cC}'$ with $\herm vv=1$ whose
border is admissible. At level $3$ we also require that the border has no zero column. A separate program, which shares
no code with the enumeration and uses no isomorph rejection, counted the admissible classes $v+\widehat{\cC}'$ for each class of the previous level. In the first count at level $2$, each class is weighted by the fraction of its labelled codes whose last column is nonzero. The
two counts agree exactly (Table~\ref{tab:mass}).

\begin{table}[t]
\centering
\begin{tabular}{lrr}
\toprule
level & classes & labelled codes\\
\midrule
$1$ & $7$ & $68{,}109{,}375$\\
$2$ (last column nonzero) & $934$ & $259{,}372{,}968{,}750{,}000$\\
$3$ & $2{,}003{,}738$ & $55{,}166{,}577{,}037{,}031{,}250{,}000$\\
\bottomrule
\end{tabular}
\caption{The numbers of classes and of labelled admissible codes at the levels $1$--$3$. At level $2$ only codes
with a nonzero last column are counted, and at level $3$ only codes without zero columns. Both ways of counting give
the same numbers of labelled codes.}\label{tab:mass}
\end{table}

The equality certifies the lists by induction on the level. Assume that the previous level is complete. Then the
second count is the number of labelled codes of the level. The keys of the classes are canonical forms, so no class
is stored twice. The stabiliser orders are exact: the graph gives the stabiliser without the Frobenius map, and the
Frobenius factor is found by comparing keys. So each stored class contributes exactly its number of labelled codes,
and a missing class would make the first count too small. Hence equality shows that no class is missing.

The orderly test and the rotation reduction are the only steps of the last level that discard a vector $v$ for a
reason other than a failed condition. We therefore ran the last level a second time on all $2{,}003{,}738$ classes
with both switched off ($32{,}701{,}004{,}160$ vectors $v$, about $1200$ core-hours). The number of admissible vectors in this run
is exactly five times that of the first run, as it must be by Lemma~\ref{lem:rot}. This run gives
$33{,}528{,}085$ forced pairs. Their codes $\cC_S$, mapped to canonical forms, are exactly the codes of the first run,
and every forced pair of the first run occurs among them.

We also wrote a separate program without an orderly test, a rotation reduction or precomputed
masks, and with its own tests of (N2)--(N5). We ran it on two samples of level-$3$ classes. The first has $144$
classes: $100$ uniformly random ones, the four classes that give the codes of Table~\ref{tab:extremes}, $20$ classes with at least
$12$ forced pairs each and $20$ random classes with forced pairs. The second consists of $2000$ further uniformly random classes.
On both samples the enumeration program, with both reductions switched off, reproduces all counts of the separate
program class by class. On the second sample these are $32{,}640{,}000$ vectors $v$, $21{,}523{,}550$ admissible
borders, $16{,}389{,}660$ borders satisfying (N3), $80{,}425$ pairs passing (N4) and $32{,}525$ forced pairs. On the
first sample, every forced pair that the first run stored for these classes is among those of the separate program.
On the second sample, we compared codes instead of pairs. The codes of the forced pairs that the first run stored for
these classes are among the codes of the separate program. On both samples, every code $\cC_S$
found by the separate program occurs in the list of the first run.

Finally, we mapped the forced pairs to canonical forms of the binary codes $\cC_S$ with nauty. We used the graph on the
$56$ coordinates and the $5082$ codewords of weight $16$, which span $\cC_S$. The key is the reduced echelon form of
the relabelled code. We checked that equivalent codes have equal $|\cG(\cC_S)|$, number of edges and clique number.
These three numbers were recomputed by an independent implementation for the $415$ codes of $428$ forced pairs. These are all the pairs
with at least $60$ edges or $|\cG(\cC_S)|\ge110$, together with $200$ random ones. The same implementation also recomputed the
weight enumerator and checked double evenness and invariance under $\sigma_T$. All results agree.

\subsection{The result}\label{sec:result5}

The $610{,}782$ forced pairs give $607{,}604$ inequivalent codes $\cC_S$. Except for one code with $|\Aut(\cC_S)|=55$,
all of them have $\Aut(\cC_S)=\langle\sigma_T\rangle$, of order $5$. For every forced pair, $|\cG(\cC_S)|\le120$. Every graph $\Gamma(\cC_S)$ except one
has at most $90$ edges, and the exceptional graph has $495$ edges and clique number $10$ (Table~\ref{tab:extremes}). The maximum of $495$ edges is far from
the $1680$ edges of $T(16)$ required by Proposition~\ref{prop:clique}, and even a $15$-clique, which needs $105$
edges, does not occur. The exceptional code is the unique code of this kind invariant under a Frobenius group of order
$55$, whose elements of order $5$ act with $11$ cycles and one fixed point. To see that $\Aut(\cC_S)$ is this Frobenius group, we show that it is not cyclic. An element of
order $11$ commuting with $\sigma_T$ would permute the cycles of $\sigma_T$. It would also preserve the four cycles
of the component $d_4$ of $\pi(\Fix(\cC_S))$, which are the coordinates in only one word of weight $4$
(Lemmas~\ref{lem:de12} and~\ref{lem:fixedpart}). An element of order $11$ has no orbit of length $11$ on a set of $4$
or $7$ cycles, so it would fix every cycle. On each cycle it would act as a power of $\sigma_T$, hence trivially. A
noncyclic group of order $55$ is the Frobenius group $C_{11}\rtimes C_5$.

\begin{table}[h]
\centering
\begin{tabular}{rrrr}
\toprule
$|\cG(\cC_S)|$ & edges & clique number & $|\Aut(\cC_S)|$\\
\midrule
$120$ & $30$ & $3$ & $5$\\
$120$ & $45$ & $3$ & $5$\\
$120$ & $15$ & $3$ & $5$\\
$115$ & $495$ & $10$ & $55$\\
\bottomrule
\end{tabular}
\caption{The forced residual codes with an automorphism of type $5$-$(11,1)$ that have $|\cG(\cC_S)|=120$ or more than $90$
edges.}\label{tab:extremes}
\end{table}

The reduction of Theorem~\ref{thm:reduction} and the enumeration of Section~\ref{sec:enum} now give the main
result of this section.

\begin{theorem}\label{thm:order5}
No doubly-even self-dual $[72,36,16]$ code has an automorphism of order $5$.
\end{theorem}

\begin{proof}
Suppose that $\cC$ is a doubly-even self-dual $[72,36,16]$ code with an automorphism $\sigma$ of order $5$. By
Theorem~\ref{thm:reduction}, there is a pair $(\widehat{\cC},(J,\Pi))$ that satisfies (N1)--(N6). By Remark~\ref{rem:equiv},
we may replace $\widehat{\cC}$ by any code in its $\cM_{11}$-class. By Lemma~\ref{lem:chain}, $\widehat{\cC}$ arises from a code of
level $1$ by three borders. By Lemma~\ref{lem:orderly} and induction on the level, the stored lists of levels $1$--$3$
are complete, and the last level reaches a code in the $\cM_{11}$-class of $\widehat{\cC}$. By Lemma~\ref{lem:rot}, the
rotation reduction loses no class. Since the last level tests all $9900$ arrangements, the pair is equivalent to one
of the forced pairs found. Equivalent codes $\cC_S$ have isomorphic graphs $\Gamma(\cC_S)$. As reported above, every graph
$\Gamma(\cC_S)$ of a forced pair has at most $495$ edges. But (N6) requires at least $1680$ edges. This
contradiction proves the theorem.
\end{proof}

The arguments after Lemma~\ref{lem:fixedword} that lead to (N1)--(N5) use only that $\cC_S$ is a forced residual code
with an automorphism $\sigma_T$ of type $5$-$(11,1)$. Conversely, every pair that satisfies (N1)--(N5) gives a forced
residual code with this automorphism. So the enumeration also shows that there are exactly $607{,}604$ forced residual codes with an automorphism of type $5$-$(11,1)$ up to
equivalence. Their graphs have at most $495$ edges, so by Proposition~\ref{prop:clique} none of them is the residual code of a doubly-even self-dual $[72,36,16]$ code.

\begin{remark}[Relation to~\cite{T}]\label{rem:T5}
Theorem~\ref{thm:order5} is also~\cite[Theorem~A]{T}. The proof there does not use the residual code. It describes the rest of
$\cC$ over its fixed code by a $7\times7$ unitary matrix over $\F_{16}$. A search over $2.15\cdot10^{10}$ partial
matrices shows that no such matrix gives minimum weight $16$. The proof above lists all
$607{,}604$ candidates for the $[56,21,16]$ code $\cC_S$ and tests (N6) on each. The two searches run over
different objects and share no program.
\end{remark}

\section{A Klein four group}\label{sec:redklein}

In this section we prove that the automorphism group of a doubly-even self-dual $[72,36,16]$ code contains no Klein
four group (Theorem~\ref{thm:klein}). Let $\cC$ be such a code, and let $V=\langle\sigma,\tau\rangle\le\Aut(\cC)$ be a
Klein four group, generated by the involutions $\sigma$ and $\tau$. We describe $\cC$ by a symmetric form as in
Section~\ref{sec:inv}. This form is now invariant under the involution $\bt$ induced by $\tau$ (Section~\ref{sec:kleinsetup}). Then we sort the conditions on the
form into two stages (Theorem~\ref{thm:kleinreduction}), and a computer search shows that no form satisfies them
(Sections~\ref{sec:kleinsearch} and~\ref{sec:kleinchecks}).

\subsection{The description by a symmetric form}\label{sec:kleinsetup}

By Lemma~\ref{lem:invinvol}, the involutions of $\Aut(\cC)$ are fixed-point-free, and $\cC$ is a free module over the group algebra of each of them.
Since $\sigma$, $\tau$ and $\sigma\tau$ have no fixed points, every orbit of $V$ on the coordinates has length $4$, so
$V$ has $18$ orbits. In each orbit $\{i,i\sigma,i\tau,i\sigma\tau\}$ we call $i$ and $i\tau$ \emph{first} coordinates and
$i\sigma$ and $i\sigma\tau$ \emph{second} coordinates. We write a vector as $(c_1\mid c_2)$, with $c_1$ on the first
and $c_2$ on the second coordinates. We index the two halves so that $\sigma$ exchanges the positions of $c_1$ and
$c_2$ with the same index. Then $\sigma$ exchanges the two halves, and
$\tau$ acts on both halves by the same fixed-point-free involution $\bt$ of the $36$ positions. The same starting
point is used in~\cite[Section~3.1, Lemma~1]{BDN} for the groups $A_4$ and $D_8$. It consists of the $41$ self-dual $[36,18,8]$ codes together with the classes of fixed-point-free involutions in their
automorphism groups.

By Lemma~\ref{lem:invinvol}, Lemma~\ref{lem:form}(b) applies to $\cC$ and $\sigma$. The following lemma translates the
invariance of $\cC$ under $\tau$ into the invariance of the form $\beta$ under $\bt$. Its part~(b) is the converse
used in Theorem~\ref{thm:kleinreduction}.

\begin{lemma}\label{lem:kleinform}
\begin{enumerate}[label=(\alph*)]
\item Let $\cC$ be a doubly-even self-dual $[72,36,16]$ code, let $V=\langle\sigma,\tau\rangle\le\Aut(\cC)$ be a
  Klein four group, and order the coordinates as above. Let $\cC_{36}$ and $\beta$ be as in Lemma~\ref{lem:form}(b) for
  $\cC'=\cC$ and the involution $\sigma$. Then $\cC_{36}$ is a self-dual $[36,18,8]$ code, $\bt\in\Aut(\cC_{36})$, and
  $\beta(\bt f,\bt g)=\beta(f,g)$ for all $f,g\in\cC_{36}$.
\item Conversely, let $\cC_{36}$ be a self-dual code of length $36$ with a fixed-point-free involution $\bt\in\Aut(\cC_{36})$, let
  $\beta\in\cB(\cC_{36})$ be $\bt$-invariant, and let $\tau$ be the permutation $(c_1\mid c_2)\mapsto(\bt c_1\mid\bt c_2)$.
  Then $\cC(\beta)$ is a doubly-even self-dual code of length $72$ that is invariant under $\sigma$ and $\tau$.
\end{enumerate}
\end{lemma}

\begin{proof}
(a) By Lemma~\ref{lem:invinvol}, $d(\cC_{36})\ge8$. A self-dual code of length $36$ has minimum weight at most $8$~\cite[Theorem~5]{Ra},
so $\cC_{36}$ is a self-dual $[36,18,8]$ code. The involution $\tau$ maps each word $(s\mid s+f)$ of $\cC$ to the word $(\bt
s\mid\bt s+\bt f)$ of $\cC$. Since $\cC_{36}=\{c_1+c_2:(c_1\mid c_2)\in\cC\}$, this gives $\bt\cC_{36}=\cC_{36}$, that is,
$\bt\in\Aut(\cC_{36})$. The same mapping also gives $\lambda(\bt f)=\bt\lambda(f)$ for the cosets $\lambda(f)$ of
Lemma~\ref{lem:form}(b). Since $\bt$ permutes the positions, it preserves the dot product. Hence
\[\beta(\bt f,\bt g)=\lambda(\bt f)\cdot\bt g=\bt\lambda(f)\cdot\bt g=\lambda(f)\cdot g=\beta(f,g).\]

(b) By Lemma~\ref{lem:form}(a), $\cC(\beta)$ is a doubly-even self-dual code of length $72$, and it is invariant
under $\sigma$. Let $(s\mid s+f)\in\cC(\beta)$, and let $g\in\cC_{36}$. Then $\bt g\in\cC_{36}$. Since $\bt$ is an involution
that preserves the dot product and $\beta$ is $\bt$-invariant, we have
\[\bt s\cdot g=s\cdot\bt g=\beta(f,\bt g)=\beta(\bt f,g).\]
Since also $\bt f\in\cC_{36}$, the definition of $\cC(\beta)$ gives $(\bt s\mid\bt s+\bt f)\in\cC(\beta)$. This vector is
the image of $(s\mid s+f)$ under $\tau$. Hence $\cC(\beta)$ is invariant under $\tau$.
\end{proof}

By Lemma~\ref{lem:kleinform}(a), the code $\cC_{36}$ is one of the $41$ self-dual $[36,18,8]$ codes~\cite{AMG}. Replacing
$(\sigma,\tau)$ by a conjugate pair replaces $\bt$ by a conjugate in $\Aut(\cC_{36})$. We computed the automorphism groups of
the $41$ codes with nauty~\cite{McK}, from two different sets of generating words, and listed their conjugacy classes
of fixed-point-free involutions. There are $119$ classes of pairs $(\cC_{36},\bt)$. The fixed code $\cC_{36}^{\bt}$ has dimension
$9$ for $84$ of them, $10$ for $31$, and $11$ for $4$.

The choice of the first coordinate in an orbit of $V$ is free. For a set $X$ of positions, let
$\kappa_X(f,g)=|\supp f\cap\supp g\cap X|\bmod2$. Exchanging the first and second coordinates at the positions $k$ and $\bt k$ of one
orbit gives an equivalent code and adds $\kappa_{\{k,\bt k\}}$ to $\beta$ (Remark~\ref{rem:invtransposition}). Let $\cN$ be the span of these $18$ forms. The search runs over the forms modulo $\cN$, with fixed
representatives. The $\bt$-invariant forms in $\cB(\cC_{36})$ modulo $\cN$ form an affine space of dimension $64$ for
$r=\dim\cC_{36}^{\bt}=9$, $64$ or $65$ for $r=10$, and $66$ for $r=11$.

We verify these dimensions by counting the $\bt$-invariant forms, the conditions that~\eqref{eq:de} imposes on them,
and the dimension of $\cN$. Every finite-dimensional $\F_2\langle\bt\rangle$-module is a direct sum of trivial
modules of dimension $1$ and free modules of dimension $2$. Since $\dim\cC_{36}=18$ and $\dim\cC_{36}^{\bt}=r$, the code $\cC_{36}$ is a
direct sum of $18-r$ free and $2r-18$ trivial $\F_2\langle\bt\rangle$-modules. So $\cC_{36}$ has a basis permuted by $\bt$,
and $(1+\bt)\cC_{36}$ has dimension $18-r$. The $\bt$-invariant symmetric bilinear forms on $\cC_{36}$ are the functions on the
$\bt$-orbits of unordered pairs of (not necessarily distinct) basis vectors. Put $b=2r-18$. Of the $\binom{19}{2}=171$
unordered pairs, $\binom{b+1}{2}$ consist of fixed basis vectors, and $18-r$ consist of the two basis vectors of one
free module. These are the pairs fixed by $\bt$. So Burnside's lemma gives $(171+\binom{b+1}{2}+18-r)/2$ orbits,
that is, $90$, $91$ and $94$ for $r=9$, $10$ and $11$.

Next we count the conditions. Since $\beta$ is symmetric, $f\mapsto\beta(f,f)$ is additive. Since $\cC_{36}$ is self-dual,
$f\mapsto\tfrac12\wt(f)\bmod2$ is linear on $\cC_{36}$. So the map $f\mapsto\beta(f,f)+\beta(f,\one)+\tfrac12\wt(f)$ is
linear on $\cC_{36}$. For a $\bt$-invariant $\beta$ it vanishes on $(1+\bt)\cC_{36}$, a subspace of codimension $r$. Indeed, for
$f=g+\bt g$ with $g\in\cC_{36}$ we have $\beta(f,f)=\beta(g,g)+\beta(\bt g,\bt g)=0$ and
$\beta(f,\one)=\beta(g,\one)+\beta(\bt g,\bt\one)=0$. Also
$\tfrac12\wt(f)=\wt(g)-|\supp g\cap\supp\bt g|\equiv g\cdot\bt g\pmod2$, because $\wt(g)$ is even. Moreover
$g\cdot\bt g=0$, because $g,\bt g\in\cC_{36}=\cC_{36}^\perp$. At $f=\one$ the map takes the value
$\beta(\one,\one)+\beta(\one,\one)+18\equiv0$. For a linear functional $\chi$ on $\cC_{36}$ that vanishes on $(1+\bt)\cC_{36}$, the
form $\beta=\chi\otimes\chi$ is $\bt$-invariant and has $\beta(f,f)+\beta(f,\one)=\chi(f)(1+\chi(\one))$. If
$\chi(\one)=0$, this is $\chi(f)$. So every linear functional on $\cC_{36}/(1+\bt)\cC_{36}$ that vanishes at $\one$ occurs as
$f\mapsto\beta(f,f)+\beta(f,\one)$, and $f\mapsto\tfrac12\wt(f)$ is such a functional. Hence~\eqref{eq:de} has
$\bt$-invariant solutions, and it imposes $r$ independent conditions if $\one\in(1+\bt)\cC_{36}$, and $r-1$ otherwise. We checked for
each of the $119$ classes whether $\one\in(1+\bt)\cC_{36}$. The second case occurs for $9$ of the $31$ classes with $r=10$
and for no other class.

Finally, $\dim\cN=17$. The sum of the $18$ generators is the dot product, which vanishes on $\cC_{36}$. Any other relation
would make $\kappa_{X}$ vanish on $\cC_{36}$ for a union $X$ of between $1$ and $17$ orbits of $\bt$. Since
$\kappa_{X}(f,g)=(f\cap X)\cdot g$, the map $f\mapsto f\cap X$ would then map $\cC_{36}$ into $\cC_{36}^\perp=\cC_{36}$. So both
projections, onto the coordinates in $X$ and onto the others, would preserve $\cC_{36}$, and $\cC_{36}$ would be the direct sum of
its subcodes supported on these two sets. Taking duals shows that both subcodes are self-dual. The shorter one has
length at most $18$, so its minimum weight is at most $4$~\cite[Theorem~5]{Ra}. This contradicts $d(\cC_{36})=8$. The generators satisfy the homogeneous part of~\eqref{eq:de}, since $\kappa_X(f,f)=\kappa_X(f,\one)$ for
every $f\in\cC_{36}$ and every set $X$. Hence the affine space above has dimension $90-9-17=64$ for $r=9$, $91-10-17=64$ or
$91-9-17=65$ for $r=10$, and $94-11-17=66$ for $r=11$.

\subsection{The conditions, and the two stages}\label{sec:kleinstages}

By Lemma~\ref{lem:invcodes}(b), a codeword $c$ over $v\in\cC_{36}$ has weight $\wt(v)+2|e(c)|$. By
Lemma~\ref{lem:invcodes}(c), for nonzero $v\in\cC_{36}$ of weight at most $14$, a set $e$ of positions outside $\supp v$ occurs as
$e(c)$ for a codeword $c$ over $v$ if and only if $e\cdot g=\beta(v,g)$ for all $g\in S_v$. This gives the following criterion for minimum weight
$16$.

\begin{lemma}\label{lem:condition}
Let $\cC_{36}$ be a self-dual code of length $36$ with a fixed-point-free involution $\bt\in\Aut(\cC_{36})$, and let
$\beta\in\cB(\cC_{36})$ be $\bt$-invariant. Then the code $\cC(\beta)$ of Lemma~\ref{lem:kleinform}(b) has minimum weight
$16$ if and only if $d(\cC_{36})=8$ and, for every $v\in\cC_{36}$ of weight $8$, $10$ or $12$, the functional $\beta(v,\cdot)$ on
$S_v$ is not of the form $g\mapsto e\cdot g$ with $e$ supported outside $\supp v$ and $\wt(e)<(16-\wt(v))/2$.
\end{lemma}

\begin{proof}
If $d(\cC_{36})<8$, let $s\in\cC_{36}$ be a nonzero word of weight less than $8$. By Lemma~\ref{lem:form}(a), $(s\mid s)$ is a word
of $\cC(\beta)$ of weight $2\wt(s)<16$, so neither side holds. Now let $d(\cC_{36})\ge8$. A self-dual code of length $36$
has minimum weight at most $8$, so $d(\cC_{36})=8$, and Lemma~\ref{lem:invcodes} applies. Every word $c$ of $\cC(\beta)$ lies
over exactly one word $v=f(c)$ of $\cC_{36}$, and $\wt(c)=\wt(v)+2|e(c)|$ by Lemma~\ref{lem:invcodes}(b). All weights in $\cC_{36}$
are even, and the nonzero ones are at least $8$. We consider the words over $v$ according to $\wt(v)$.

If $v=0$, the words over $v$ are the words $(s\mid s)$ with $s\in\cC_{36}$ by Lemma~\ref{lem:invcodes}(a). Their weights
$2\wt(s)$ are $0$ or at least $16$.

If $\wt(v)\in\{8,10,12\}$, a word $c$ over $v$ has weight less than $16$ exactly when $|e(c)|<(16-\wt(v))/2$. By
Lemma~\ref{lem:invcodes}(c), a set $e$ of positions outside $\supp v$ is $e(c)$ for a word $c$ over $v$ if and only if
$e\cdot g=\beta(v,g)$ for all $g\in S_v$. So all words over $v$ have weight at least $16$ if and only if the condition
on $v$ in the lemma holds.

If $\wt(v)=14$, a word over $v$ of weight less than $16$ would have weight $14$. This is impossible, since
$\cC(\beta)$ is doubly even by Lemma~\ref{lem:form}(a).

If $\wt(v)\ge16$, every word over $v$ has weight at least $\wt(v)\ge16$.

These cases cover every $v\in\cC_{36}$. For $d(\cC_{36})=8$, a word $s\in\cC_{36}$ of weight $8$ gives the word $(s\mid s)$ of weight
$16$ by Lemma~\ref{lem:invcodes}(a). Hence, for $d(\cC_{36})=8$, the code $\cC(\beta)$ has minimum weight $16$ if and only
if the condition holds for every $v\in\cC_{36}$ of weight $8$, $10$ or $12$. Together with the case $d(\cC_{36})<8$, this proves the
lemma.
\end{proof}

We call the statement about $v$ in Lemma~\ref{lem:condition} the \emph{condition of $v$}. It involves $\beta$ only
through the row $\beta(v,\cdot)$. The condition of $v$ holds if and only if the condition of $\bt v$ holds, since $\bt$ maps $S_v$ onto $S_{\bt v}$ and
$\beta(\bt v,\bt g)=\beta(v,g)$. It does not change when an element of $\cN$ is added to $\beta$, because
$\kappa_X(v,g)=0$ for every set $X$ and every $g\in S_v$.

We sort the conditions into two stages. Let $w=1+\bt$, so that $w\cC_{36}=(1+\bt)\cC_{36}$. By the decomposition
of $\cC_{36}$ in Section~\ref{sec:kleinsetup}, $\cC_{36}/w\cC_{36}$ has dimension $r=\dim\cC_{36}^{\bt}$. We choose $t_1,\dots,t_r\in\cC_{36}$ whose
images form a basis of $\cC_{36}/w\cC_{36}$. The \emph{first stage} is the restriction of $\beta$ to $w\cC_{36}\times\cC_{36}$. Since
$\beta((1+\bt)g,f)=\beta(g,(1+\bt)f)$ for $f,g\in\cC_{36}$, it is given by the symmetric form
$(g,f)\mapsto\beta((1+\bt)g,f)$ on $\cC_{36}/\cC_{36}^{\bt}$. The conditions of the words of $w\cC_{36}$ involve only the first stage,
since the condition of $v$ involves only $\beta(v,\cdot)$. The \emph{second stage} is the symmetric matrix
$M=(\beta(t_i,t_j))_{i,j\le r}$.

The next lemma shows that, once the first stage is fixed, the conditions of the words of a coset $\sum_ia_it_i+w\cC_{36}$ depend only
on the vector $Ma$, where $a=(a_i)\in\F_2^r$.

\begin{lemma}\label{lem:rows}
Let $\cC_{36}$ be a self-dual code of length $36$ with minimum weight at least $8$ and a fixed-point-free involution
$\bt\in\Aut(\cC_{36})$, let $\beta\in\cB(\cC_{36})$ be $\bt$-invariant, and let $w$, $t_1,\dots,t_r$ and $M$ be as above. Fix the
first stage. Then for every coset $t=\sum_ia_it_i+w\cC_{36}\ne w\cC_{36}$ there is a set $\cA_t\subseteq\F_2^{r}$, depending only on
$t$ and the first stage, such that the conditions of all words of the coset hold if and only if $Ma\in \cA_t$. Hence
$\cC(\beta)$ has minimum weight $16$ if and only if the conditions of the words of $w\cC_{36}$ hold and $Ma\in \cA_t$ for all
$2^{r}-1$ cosets.
\end{lemma}

\begin{proof}
Let $v=\sum_ia_it_i+x$ with $x\in w\cC_{36}$ be a word of the coset $t$, and let $g=\sum_jb_jt_j+x'\in S_v$ with $x'\in w\cC_{36}$.
Since $\beta$ is bilinear and symmetric,
\[\beta(v,g)=\sum_{i,j}a_ib_jM_{ij}+\beta\Bigl(x',\sum_ia_it_i\Bigr)+\beta(x,g).\]
The last two terms are values of the first stage, since $x,x'\in w\cC_{36}$. The first term is $b\cdot Ma$ for the vectors
$a=(a_i)$ and $b=(b_j)$ of $\F_2^r$, and $b$ depends only on $g$. So, for a fixed first stage, the functional
$\beta(v,\cdot)$ on $S_v$ is determined by $Ma$. For $y\in\F_2^r$, replace $b\cdot Ma$ by $b\cdot y$ in this formula. Let $\cA_v$ be the set of $y$ for
which the resulting functional on $S_v$ satisfies the condition of $v$. Let $\cA_t$ be the intersection of the sets $\cA_v$ over the words $v$ of weight $8$,
$10$ or $12$ in the coset ($\cA_t=\F_2^r$ if there is no such word). Then the conditions of all words of the coset hold if and only
if $Ma\in\cA_t$. Every word of $\cC_{36}$ lies in $w\cC_{36}$ or in exactly one coset $t\ne w\cC_{36}$. Since a self-dual code of length
$36$ has minimum weight at most $8$, we have $d(\cC_{36})=8$, and the last statement follows from
Lemma~\ref{lem:condition}.
\end{proof}

Lemmas~\ref{lem:kleinform}, \ref{lem:condition} and~\ref{lem:rows} together give the following reduction.

\begin{theorem}\label{thm:kleinreduction}
Let $\cC$ be a doubly-even self-dual $[72,36,16]$ code whose automorphism group contains a Klein four group. Then, for
one of the $119$ classes $(\cC_{36},\bt)$, there is a $\bt$-invariant symmetric bilinear form $\beta$ on $\cC_{36}$
satisfying~\eqref{eq:de} with the following properties, where $w=1+\bt$ and $t_1,\dots,t_r\in\cC_{36}$ give a basis of
$\cC_{36}/w\cC_{36}$:
\begin{enumerate}[label=(K\arabic*)]
\item the conditions of the words of $w\cC_{36}$ hold (they involve only $\beta$ on $w\cC_{36}\times\cC_{36}$);
\item $Ma\in\cA_t$ for every coset $t=\sum_ia_it_i+w\cC_{36}\ne w\cC_{36}$, where $M=(\beta(t_i,t_j))$ and $\cA_t$ is the set of
  Lemma~\ref{lem:rows}.
\end{enumerate}
Conversely, for any of the $119$ classes, a $\bt$-invariant symmetric bilinear form on $\cC_{36}$ satisfying~\eqref{eq:de},
(K1) and (K2) gives such a code.
\end{theorem}

\begin{proof}
Let $V=\langle\sigma,\tau\rangle\le\Aut(\cC)$ be a Klein four group, and order the coordinates as in
Section~\ref{sec:kleinsetup}. By Lemma~\ref{lem:invinvol}, Lemma~\ref{lem:form}(b) gives a self-dual code $\cC_{36}$ and a
form $\beta\in\cB(\cC_{36})$ with $\cC=\cC(\beta)$. By Lemma~\ref{lem:kleinform}(a), $\cC_{36}$ is a self-dual $[36,18,8]$ code,
$\bt\in\Aut(\cC_{36})$, and $\beta$ is $\bt$-invariant. So, up to equivalence, $(\cC_{36},\bt)$ is one of the $119$ classes. Since
$\cC$ has minimum weight $16$, Lemma~\ref{lem:condition} shows that the conditions of all words of $\cC_{36}$ of weight $8$, $10$
or $12$ hold. The conditions of the words of $w\cC_{36}$ are (K1), and Lemma~\ref{lem:rows} turns the others into (K2).

Conversely, let $\beta$ be a $\bt$-invariant form in $\cB(\cC_{36})$ that satisfies (K1) and (K2). By
Lemma~\ref{lem:kleinform}(b), $\cC(\beta)$ is a doubly-even self-dual code of length $72$ that is invariant under
$\sigma$ and $\tau$. The involution $\sigma$ exchanges the halves, and $\tau$ acts on both halves by $\bt$. So they
are distinct and commute, and they generate a Klein four group. By Lemma~\ref{lem:rows}, $\cC(\beta)$ has
minimum weight $16$.
\end{proof}

Freeness of $\cC$ over $\tau$ and over $\sigma\tau$~\cite[Theorem~3.1]{N} gives two further conditions on the rows of
the words of $\cC_{36}^{\bt}\setminus w\cC_{36}$. By this freeness, the fixed codes of $\tau$ and $\sigma\tau$ are $(1+\tau)\cC$ and
$(1+\sigma\tau)\cC$, and their words lie over words of $w\cC_{36}$. So no word over $v\in\cC_{36}^{\bt}\setminus w\cC_{36}$ is fixed by
$\tau$ or by $\sigma\tau$. These conditions shorten the search, but the result does not need them. We ran every class
with $\cC_{36}^{\bt}\ne w\cC_{36}$ both with and without these conditions.

\subsection{The search}\label{sec:kleinsearch}

For a first stage that satisfies its conditions, we choose the rows of $M$ in the order $t_1,t_2,\dots$. When the row
of $t_i$ is chosen, the rows of the cosets $t_i+s$ with $s$ in the span of $t_1,\dots,t_{i-1}$ are known, and each is
tested against its set $\cA_{t_i+s}$. Every coset other than $w\cC_{36}$ is tested exactly once along a branch, so a branch of
length $r$ gives a code of minimum weight $16$ by Lemma~\ref{lem:rows}. The entries of $M$ are subject to the linear
equations left by~\eqref{eq:de} and by the normalisation modulo $\cN$, so a row brings fewer new unknowns than it has
entries. We choose the basis once per class, greedily. For this choice we tabulate the sets $\cA_t$ for four first-stage
assignments. The next basis vector is the $t$ that minimises $2^{u(t)}\prod_s\delta(t+s)$. Here $u(t)$ is the
number of new unknowns in the row of $t$. For a coset $t'$, $\delta(t')$ is the density of $\cA_{t'}$ among the rows
that the linear equations allow. The product runs over the vectors $s$ in the span of the vectors chosen so far. Five
classes with $r=10$ have first-stage assignments that satisfy their conditions. For them, such an assignment then takes
$200$ to $1000$ partial matrices, $2\cdot10^4$ to $10^5$ tests and $0.4$ to $2.6$ milliseconds on average.

In the first stage the conditions of the words of $w\cC_{36}$ are evaluated for every assignment. Before that, their linear
consequences (the affine hulls of the allowed values, iterated) are added to the equations.

Two symmetries reduce the first stage. The centraliser $Z$ of $\bt$ in $\Aut(\cC_{36})$ acts by
$\beta\mapsto\beta(g\,\cdot,g\,\cdot)$ and maps solutions to solutions. It acts on the combinations of first-stage
values that vanish on $\cN$, and the conditions of the words of $w\cC_{36}$ depend only on these. For the second symmetry,
let $Y_1$ be a set of $18$ positions of the first half, one from each orbit of $\bt$, and let $Y_2$ be its complement.
Let $\xi$ exchange each position of $Y_2$ with its partner under $\sigma$. Then $\xi$ commutes with $\sigma$,
$\xi\tau\xi^{-1}=\sigma\tau$, and $\xi$ maps $(s\mid s+f)$ to $(s+f'\mid s+f'+f)$, where $f'$ is the part of $f$ on
$Y_2$. Since $f'\cdot g=\kappa_{Y_2}(f,g)$, this gives $\xi\cC(\beta)=\cC(\beta+\kappa_{Y_2})$. Moreover
$\kappa_{Y_2}=\kappa_{Y_1}$ on $\cC_{36}$, because $\kappa_{Y_1}+\kappa_{Y_2}$ is the dot product, which vanishes on $\cC_{36}$. The form
$\kappa_{Y_1}$ is $\bt$-invariant, since $\bt Y_1=Y_2$, and it satisfies the homogeneous part of~\eqref{eq:de}. It is not in
$\cN$. Indeed, if it were, then $\kappa_{X}$ would vanish on $\cC_{36}$ for a set $X$ with one position in each orbit of $\bt$,
obtained from $Y_1$ by exchanging the two positions of some orbits. Then $f\mapsto f\cap X$ would map $\cC_{36}$ into
$\cC_{36}^\perp=\cC_{36}$. As in the computation of $\dim\cN$, $\cC_{36}$ would then be the direct sum of two self-dual codes of length
$18$, whose minimum weight is at most $4$~\cite[Theorem~5]{Ra}. This contradicts $d(\cC_{36})=8$. So $\beta\mapsto\beta+\kappa_{Y_1}$ maps solutions to solutions and is not one of the
normalisations in $\cN$. We search only the smallest element of each orbit of the group generated by $Z$ and this translation,
together with all values of the other first-stage coordinates. Table~\ref{tab:klein} gives the sizes of the searches.

\begin{table}[h]
\centering\small\setlength{\tabcolsep}{5pt}
\begin{tabular}{rrrrrrrrr}
\toprule
$r$ & classes & empty & first stage & below & assignments & searched & tests & core-hours\\
\midrule
$9$ & $84$ & $22$ & $34$--$40$ ($28$) & $24$--$30$ & $5.6\cdot10^7$ & $5.2\cdot10^6$ & $3.4\cdot10^{10}$ & $0.15$\\
$10$ & $31$ & $26$ & $23$--$28$ ($8$--$18$) & $29$--$38$ & $1.5\cdot10^8$ & $6.2\cdot10^6$ & $3.4\cdot10^{11}$ & $2.2$\\
$11$ & $4$ & $2$ & $11$--$12$ ($1$--$2$) & $45$ & $6144$ & $4096$ & $6.4\cdot10^{11}$ & $2.9$\\
\bottomrule
\end{tabular}
\caption{The search for a Klein four group, by the dimension $r$ of $\cC_{36}^{\bt}$. ``Empty'': classes with no first-stage
assignment satisfying the conditions of the words of $w\cC_{36}$ ($7$ of them by linear consequences alone). ``First stage''
and ``below'': the numbers of free coordinates of the two stages, those of the first stage after the linear
consequences are added, with the part on which $Z$ acts in brackets. ``Assignments'': first-stage assignments
satisfying their conditions. ``Searched'': those left after the orbits of $Z$ and the translation by $\kappa_{Y_1}$ (the
class with $2^{11}$ assignments was searched without the symmetry).
No class has a solution.}
\label{tab:klein}
\end{table}

\subsection{Checks}\label{sec:kleinchecks}

We checked the search as follows.
\begin{itemize}[nosep]
\item We checked the conditions against the definition. For random forms we built the code of length $72$ from $\cC_{36}$
  and $\beta$ alone. For every word $v$ of $\cC_{36}$ of weight less than $16$, we computed the minimum weight of the words over $v$ by
  listing all $2^{18}$ of them. All $488{,}944$ verdicts of the conditions as used in the search, for six classes and
  four forms each, agree with this computation.
\item We ran the search on a code that exists. The group $\mathrm{PSL}(2,47)$ of the extended quadratic residue code
  $q_{48}$ has two classes of Klein four groups. For one of them, with minimum weight $12$ in place of $16$, the search returns $192$
  forms. With the orbits of $Z$ it returns $96$ forms, whose images under $Z$ are the same $192$. These $192$ forms include the
  form of $q_{48}$, and all of them give doubly-even self-dual $[48,24,12]$ codes.
\item In every run, the orbit sizes of the searched assignments add up to the number of assignments that satisfy the
  first-stage conditions.
\item An earlier version of the program searched every first-stage assignment, without the symmetries, for the five
  classes with $r=10$ that have such assignments. It found no solution.
\item A second program was written separately, starting from the description above. It recomputes the automorphism groups and
  the $119$ classes from the list of the $41$ codes. It takes as first stage the values of $\beta$ on $w\cC_{36}\times\cC_{36}$
  modulo $\cN$ and fills in $M$ one column at a time. It uses neither the linear consequences nor $\kappa_{Y_1}$. It finds no
  solution in any class, with and without the orbits of $Z$, and it reproduces the $50$ classes with empty first stage
  and the counts for $q_{48}$. After the conditions violated by a random form are deleted, it finds that form in each
  of $7$ classes. Its conditions agree with the minimum weights of the codes for $44$ forms in $11$ classes
  ($525{,}168$ verdicts).
\end{itemize}

Theorem~\ref{thm:kleinreduction} and the search give the main result of this section.

\begin{theorem}\label{thm:klein}
The automorphism group of a doubly-even self-dual $[72,36,16]$ code contains no Klein four group.
\end{theorem}

\begin{proof}
Suppose that the automorphism group of a doubly-even self-dual $[72,36,16]$ code $\cC$ contains a Klein four group.
By Theorem~\ref{thm:kleinreduction}, for one of the $119$ classes there is a form $\beta$ satisfying (K1) and (K2).
Adding an element of $\cN$ to $\beta$ does not change the conditions (Section~\ref{sec:kleinstages}), and the
symmetries of Section~\ref{sec:kleinsearch} map solutions to solutions. For every first-stage assignment satisfying
(K1), up to $\cN$ and the symmetries above, the search runs through the matrices $M$ row by row. It discards a
partial matrix only when, for some coset, the row of that coset is already determined and fails its test. No matrix passes all tests. For $\cC_{36}^{\bt}\ne w\cC_{36}$ the same holds without the freeness
conditions, and for $\cC_{36}^{\bt}=w\cC_{36}$ these conditions are empty. Hence no form satisfies (K1) and (K2), a contradiction.
\end{proof}

\begin{remark}[Relation to~\cite{T}]\label{rem:Tklein}
Theorem~\ref{thm:klein} is also~\cite[Proposition~3.8]{T}, and it follows from~\cite[Theorem~D]{T}. The proof
of~\cite[Proposition~3.8]{T} starts from the same $119$ classes $(\cC_{36},\bt)$ and assigns the Gram matrix of $\beta$ row
by row ($6.08\cdot10^{10}$ nodes). Ours uses the two stages and Lemma~\ref{lem:rows}. The two computations share no
program.
\end{remark}

\section{Automorphisms of order $3$}\label{sec:order3}

In this section we prove that a doubly-even self-dual $[72,36,16]$ code $\cC$ has no automorphism of order $3$
(Theorem~\ref{thm:order3}). Section~\ref{sec:order3red} reduces the existence of an automorphism of order $3$ to the existence of a bijection between the
coordinates of a Hermitian self-dual $[24,12,8]$ code $\widetilde{\cC}$ over $\F_4$ and the points of the Golay code. The bijection
is subject to three conditions. The reduction rests on~\cite{H}, and we include the short proof of Lemma~\ref{lem:gluing3}.
Section~\ref{sec:h24} lists the codes $\widetilde{\cC}$ by our own computation (Proposition~\ref{prop:h24}).
Section~\ref{sec:order3golay} turns the search for the bijection into a search for a Golay code on the coordinates of
$\widetilde{\cC}$, and Section~\ref{sec:result3} reports this search, its checks and its result.

\subsection{The reduction}\label{sec:order3red}

Let $\sigma\in\Aut(\cC)$ have order $3$. Then $\sigma$ has $24$ cycles and no fixed point~\cite{Bou3}. Let $g_{24}$ be
the extended Golay code on the points $\{1,\dots,24\}$, and let $\psi\colon\F_4\to\F_2^3$ be an $\F_2$-linear
bijection onto the even-weight vectors such that $\psi(\omega a)$ is the cyclic shift of $\psi(a)$ for all $a\in\F_4$. For a Hermitian self-dual
code $\widetilde{\cC}$ of length $24$ over $\F_4$ and a bijection $\rho$ from the coordinates of $\widetilde{\cC}$ to $\{1,\dots,24\}$, let
$\cC(\widetilde{\cC},\rho)$ be the binary code of length $72$ consisting of the words
\begin{equation}\label{eq:cubic}
  g\otimes(1,1,1)+\psi_\rho(u),\qquad g\in g_{24},\ u\in\widetilde{\cC},
\end{equation}
where $\psi_\rho(u)$ carries $\psi(u_i)$ on the cycle $\rho(i)$. This code is self-dual, and the rotation of all
cycles is an automorphism of order $3$ without fixed points. Codes of this form are the cubic codes of~\cite{BBDNS}.
By the decomposition of Section~\ref{sec:huffman} for $p=3$~\cite{H}, $\cC$ is equivalent to a code of this form with
a binary self-dual code of length $24$ in place of $g_{24}$. For $g\ne0$, the word $g\otimes(1,1,1)$ has weight $3\wt(g)$, which
is divisible by $4$ and at least $16$. So that binary code is doubly even with minimum weight at least $8$, and hence
it is the Golay code~\cite{HP}. Also $d(\widetilde{\cC})\ge8$, because $\wt(\psi_\rho(u))=2\wt(u)$. A Hermitian self-dual code of
length $24$ over $\F_4$ has minimum weight at most $10$~\cite[Corollary~15]{MOSW}, and there is no Hermitian self-dual
$[24,12,10]$ code~\cite{LP}. Hence $d(\widetilde{\cC})=8$. Only the class of $\widetilde{\cC}$ up to monomial equivalence and conjugation matters,
and only the supports of its words enter below.

The following lemma computes the weights of $\cC(\widetilde{\cC},\rho)$ and turns the condition $d(\cC(\widetilde{\cC},\rho))=16$ into three
conditions on $\rho$.

\begin{lemma}\label{lem:gluing3}
Let $\widetilde{\cC}$ be a Hermitian self-dual $[24,12,8]$ code over $\F_4$, let $\rho$ be a bijection from the coordinates of $\widetilde{\cC}$
to $\{1,\dots,24\}$, and let $\cC(\widetilde{\cC},\rho)$ be the binary code formed by the words~\eqref{eq:cubic}. The word of
$\cC(\widetilde{\cC},\rho)$ belonging to $g\in g_{24}$ and $u\in\widetilde{\cC}$ has weight
\[3\wt(g)+2\wt(u)-4|\supp g\cap\rho(\supp u)|.\]
The code $\cC(\widetilde{\cC},\rho)$ is doubly even, and it has minimum weight $16$ if and only if:
\begin{enumerate}[label=(\alph*)]
\item for every word of weight $8$ of $\widetilde{\cC}$ with support $U$, no octad of $g_{24}$ meets $\rho(U)$ in $7$ or $8$ points;
\item for every word of weight $10$ of $\widetilde{\cC}$ with support $U$, the set $\rho(U)$ contains no octad of $g_{24}$;
\item for every word of weight $12$ of $\widetilde{\cC}$ with support $U$, the set $\rho(U)$ is not a dodecad of $g_{24}$.
\end{enumerate}
\end{lemma}

\begin{proof}
We first compute the weight of a word cycle by cycle. Then we show that $\cC(\widetilde{\cC},\rho)$ is doubly even. Finally we go
through the words of $g_{24}$ by weight and find the words of $\cC(\widetilde{\cC},\rho)$ of weight less than $16$.

\medskip\noindent\emph{Step 1: The weight formula.}
Let $g\in g_{24}$ and $u\in\widetilde{\cC}$. On the cycle $\rho(i)$ the word belonging to $g$ and $u$ is
$g_{\rho(i)}(1,1,1)+\psi(u_i)$. Since $\psi$ is a bijection onto the even-weight vectors of $\F_2^3$, the vector
$\psi(a)$ has weight $2$ for $a\ne0$. So the cycle $\rho(i)$ contributes $0$ if
$g_{\rho(i)}=0$ and $u_i=0$, $2$ if $g_{\rho(i)}=0$ and $u_i\ne0$, $3$ if $g_{\rho(i)}=1$ and $u_i=0$, and $1$ if $g_{\rho(i)}=1$ and
$u_i\ne0$. Put $s=|\supp g\cap\rho(\supp u)|$. Summing over the cycles, we obtain the weight
\begin{equation}\label{eq:wt3}
  3\wt(g)+2\wt(u)-4s,\qquad\text{where }s\le\min(\wt g,\wt u).
\end{equation}

\medskip\noindent\emph{Step 2: $\cC(\widetilde{\cC},\rho)$ is doubly even.}
The weights of $g_{24}$ are divisible by $4$, and those of $\widetilde{\cC}$ are even~\cite[Theorem~1]{MOSW}. So every weight
in~\eqref{eq:wt3} is divisible by $4$. Hence a weight of $\cC(\widetilde{\cC},\rho)$ that is less than $16$ is at most $12$.

\medskip\noindent\emph{Step 3: The words of weight less than $16$.}
The nonzero words of $g_{24}$ are the octads, the dodecads, the complements of the octads and $\one_{24}$, of weights
$8$, $12$, $16$ and $24$. We treat these words in four cases, using~\eqref{eq:wt3} throughout.

\medskip\noindent\emph{Case 1: $g\in\{0,\one_{24}\}$ or $u=0$.}
For $g=0\ne u$ the weight is $2\wt(u)\ge16$, since $d(\widetilde{\cC})=8$. For $u=0\ne g$ it is $3\wt(g)\ge24$, since
$d(g_{24})=8$. For $g=\one_{24}$ we have $s=\wt(u)$, so the weight is $72-2\wt(u)\ge24$. Hence no nonzero word of
this case has weight less than $16$.

\medskip\noindent\emph{Case 2: $g$ is an octad and $u\ne0$.}
The weight $24+2\wt(u)-4s$ is at most $12$ exactly when $s\ge\tfrac12\wt(u)+3$. Since $s\le8$, this does not occur
for $\wt(u)\ge12$. For $\wt(u)=8$ it means $s\ge7$, and for $\wt(u)=10$ it means $s=8$. Hence a word of this case
has weight less than $16$ if and only if condition (a) or condition (b) fails for $u$ and $g$.

\medskip\noindent\emph{Case 3: $g$ is a dodecad and $u\ne0$.}
The weight $36+2\wt(u)-4s$ is at most $12$ exactly when $s\ge\tfrac12\wt(u)+6$. Since $s\le\min(12,\wt u)$, this
occurs only for $\wt(u)=12$ and $s=12$, that is, when $\rho(\supp u)=\supp g$. Hence a word of this case has weight
less than $16$ if and only if condition (c) fails for $u$ and $g$.

\medskip\noindent\emph{Case 4: $g$ is the complement of an octad and $u\ne0$.}
The weight is $48+2\wt(u)-4s$, and $s\le\min(16,\wt u)$. If $\wt(u)\le16$, the weight is at least
$48-2\wt(u)\ge16$. Otherwise it is at least $2\wt(u)-16>16$. Hence no word of this case has weight less than $16$.

\medskip\noindent\emph{Conclusion.}
Cases~1--4 cover all pairs $(g,u)\ne(0,0)$. By Cases~2 and~3, $\cC(\widetilde{\cC},\rho)$ has a nonzero word of weight less than
$16$ if and only if one of the conditions (a), (b) and (c) fails. Moreover, since $d(\widetilde{\cC})=8$, a word $u\in\widetilde{\cC}$ of weight $8$
gives, with $g=0$, a word of weight $16$. So $\cC(\widetilde{\cC},\rho)$ has minimum weight $16$ if and only if (a), (b) and (c)
hold.
\end{proof}

By the reduction above and Lemma~\ref{lem:gluing3}, the question for order $3$ becomes a finite problem. A
doubly-even self-dual $[72,36,16]$ code with an automorphism of order $3$ exists if and only if some bijection $\rho$
satisfies conditions (a)--(c) of Lemma~\ref{lem:gluing3} for some Hermitian self-dual $[24,12,8]$ code $\widetilde{\cC}$ over
$\F_4$.

\subsection{The Hermitian self-dual $[24,12,8]$ codes}\label{sec:h24}

For a code $\widetilde{\cC}$ of length $n$ over $\F_4$ let $\mathrm{Mon}(\widetilde{\cC})$ be the group of monomial maps preserving $\widetilde{\cC}$. All
monomial maps form a group of order $3^nn!$. They preserve Hermitian self-duality, since every nonzero element of
$\F_4$ has norm $1$. We obtained the following classification by our own computation, independently of~\cite{T}
and~\cite{M}.

\begin{proposition}\label{prop:h24}
Up to monomial equivalence there are exactly $26{,}924{,}931$ Hermitian self-dual $[24,12,8]$ codes over $\F_4$. The
number $A_8$ of words of weight $8$ of these codes ranges from $513$ to $2277$, and the only code with $A_8=2277$ is
the code $g_{24}\otimes\F_4$ generated over $\F_4$ by $g_{24}$.
\end{proposition}

\begin{proof}
The proof has three steps. We classify the Hermitian self-dual codes of length $22$ (Step~1). We describe each code
of the proposition by a code of length $22$ and a linear functional on it (Step~2). Then we count the codes of the
proposition in two ways and compare the count with our list (Step~3). In Steps~1 and~3 a list is shown to be complete
by a mass formula. Its codes are pairwise inequivalent, and the number of images of a code of length $n$ under the
monomial maps is $3^nn!$ divided by the order of its group $\mathrm{Mon}$. So the sum of these numbers over the list
equals the total number of codes only if the list contains every class.

\medskip\noindent\emph{Step 1: The codes of length $22$.}
We first classified the Hermitian self-dual codes of length $22$ over $\F_4$. Our list has $578{,}446$ codes with
pairwise different canonical forms. The sum of $3^{22}22!/|\mathrm{Mon}(\widetilde{\cC}_{22})|$ over the codes $\widetilde{\cC}_{22}$ of the list is
$\prod_{i=0}^{10}(2^{2i+1}+1)$, the number of all Hermitian self-dual codes of length
$22$~\cite[Theorem~19]{MOSW},~\cite{HM}. Hence the list is complete. Exactly $377{,}014$ of these codes have minimum
weight $6$, and $723$ have minimum weight $8$.

\medskip\noindent\emph{Step 2: Codes of length $24$ from codes of length $22$.}
Put $z=(0,\dots,0,1,1)\in\F_4^{24}$. Let $\widetilde{\cC}$ be a Hermitian self-dual $[24,12,8]$ code on $\{1,\dots,24\}$, and let
$\widetilde{\cC}_{22}$ be the code obtained from the words of $\widetilde{\cC}$ with $c_{23}=c_{24}$ by deleting these two coordinates. Since $d(\widetilde{\cC})=8$, no nonzero
word of $\widetilde{\cC}$ vanishes outside $\{23,24\}$. So the words of $\widetilde{\cC}$ with $c_{23}=c_{24}$ are the words
$(y,\varphi(y),\varphi(y))$, $y\in\widetilde{\cC}_{22}$, for a linear functional $\varphi$ on $\widetilde{\cC}_{22}$. The last two coordinates of two such
words contribute $2\varphi(y)\overline{\varphi(y')}=0$ to their Hermitian product. Hence $\widetilde{\cC}_{22}$ is self-orthogonal.
The functional $c\mapsto c_{23}+c_{24}$ on $\widetilde{\cC}$ is nonzero, since otherwise $z\in\widetilde{\cC}^{\perp_H}=\widetilde{\cC}$, and $z$ has
weight $2$. So its kernel has dimension $11$. Deleting the last two coordinates is injective on this kernel, since
$d(\widetilde{\cC})=8$. Hence $\dim\widetilde{\cC}_{22}=11$, and $\widetilde{\cC}_{22}$ is Hermitian self-dual.
Deleting two coordinates lowers weights by at most $2$, so $d(\widetilde{\cC}_{22})\ge6$. Also $\varphi\ne0$. Indeed, if $\varphi=0$,
then $\widetilde{\cC}_{22}\oplus\{0\}\subseteq\widetilde{\cC}\subseteq\widetilde{\cC}_{22}\oplus\F_4^2$, and $\widetilde{\cC}$ would have a word of weight at most $2$.

Conversely, let $\widetilde{\cC}_{22}$ be a Hermitian self-dual code of length $22$ and $\varphi\ne0$ a functional on $\widetilde{\cC}_{22}$. The words
$(y,\varphi(y),\varphi(y))$ form a self-orthogonal code $\widetilde{\cC}_\varphi$ of dimension $11$. The Hermitian self-dual codes
containing $\widetilde{\cC}_\varphi$ correspond to the three isotropic points of the nondegenerate Hermitian plane $\widetilde{\cC}_\varphi^{\perp_H}/\widetilde{\cC}_\varphi$. One
of them is $\widetilde{\cC}_\varphi+\langle z\rangle$. Let $\widetilde{\cC}$ be one of the other two. Since $z\notin\widetilde{\cC}=\widetilde{\cC}^{\perp_H}$, the map
$c\mapsto c_{23}+c_{24}$ is nonzero on $\widetilde{\cC}$. Its kernel is $\widetilde{\cC}_\varphi$, so $\widetilde{\cC}$ gives back $\widetilde{\cC}_{22}$ and $\varphi$. The transposition
of the coordinates $23$ and $24$ adds $(c_{23}+c_{24})z$ to $c$. It fixes $\widetilde{\cC}_\varphi$ and $z$ but not $\widetilde{\cC}$, so it exchanges
the other two codes. Replacing $\varphi$ by a nonzero multiple changes these codes by a monomial map. Let $N(\widetilde{\cC}_{22})$ be the
number of functionals $\varphi\ne0$, up to scalars, for which these codes have minimum weight at least $8$. It depends
only on the class of $\widetilde{\cC}_{22}$.

\medskip\noindent\emph{Step 3: Counting the codes of length $24$.}
By Step~2, each functional counted by $N(\widetilde{\cC}_{22})$ has three nonzero multiples, and each multiple gives two codes $\widetilde{\cC}$.
Counting the codes $\widetilde{\cC}$ on $\{1,\dots,24\}$ in two ways gives
\[
  \sum_{[\widetilde{\cC}]}\frac{3^{24}24!}{|\mathrm{Mon}(\widetilde{\cC})|}=6\sum_{[\widetilde{\cC}_{22}]}\frac{3^{22}22!}{|\mathrm{Mon}(\widetilde{\cC}_{22})|}\,N(\widetilde{\cC}_{22}),
\]
where $[\widetilde{\cC}]$ runs through the classes of Hermitian self-dual $[24,12,8]$ codes and $[\widetilde{\cC}_{22}]$ through the $377{,}737$
classes of Hermitian self-dual codes of length $22$ with minimum weight at least $6$. Here minimum weight at least $8$
means exactly $8$ by~\cite{MOSW,LP}. We computed $N(\widetilde{\cC}_{22})$ for every $\widetilde{\cC}_{22}$, and the right-hand side is
\[
  1{,}568{,}638{,}925{,}289{,}250{,}935{,}970{,}591{,}648{,}823{,}135{,}611{,}392{,}000.
\]
We obtained our list of codes $\widetilde{\cC}$ by extending codes $\widetilde{\cC}_{22}$ by functionals counted in $N(\widetilde{\cC}_{22})$. It has $26{,}924{,}931$
codes with pairwise different canonical forms, and each of them is Hermitian self-dual with minimum weight $8$. The
sum of $3^{24}24!/|\mathrm{Mon}(\widetilde{\cC})|$ over the list is the same number. Hence the list is complete.

\medskip\noindent\emph{Conclusion.}
By Step~3 our list contains exactly one code from each class of Hermitian self-dual $[24,12,8]$ codes, so there are
$26{,}924{,}931$ classes. The values of $A_8$ computed for the codes of the list range from $513$ to $2277$, and
only one class attains $2277$. This class is that of $g_{24}\otimes\F_4$. Indeed, the words of $g_{24}\otimes\F_4$ are
the vectors $a+\omega b$ with $a,b\in g_{24}$, and the support of $a+\omega b$ is $\supp a\cup\supp b$. This union has
$8$ points exactly when the nonzero ones among $a$ and $b$ are the same octad. So $g_{24}\otimes\F_4$ is a Hermitian
self-dual $[24,12,8]$ code. Each of the $759$ octads gives $3$ words of weight $8$ of this code, so $A_8=2277$.
\end{proof}

The canonical forms were computed with Traces~\cite{McK} wherever a simple refinement of the coordinates did not
already give one. We computed the numbers $N(\widetilde{\cC}_{22})$ for all $377{,}737$ codes $\widetilde{\cC}_{22}$ a second time, by a program other
than the one that computed them first, from the words of weight $6$ of $\widetilde{\cC}_{22}$ and the syndromes of all error
patterns of weight at most $5$. The two computations agree for every code. We also rechecked
the self-duality and minimum weight $8$ of $2000$ randomly chosen codes of the list by a program that shares no
code with the search. The count $377{,}014$ agrees with~\cite[Theorem~E]{M} and the count $723$ with~\cite[Proposition~4]{HM}. The count
$26{,}924{,}931$ agrees with~\cite[Theorem~C]{T} and~\cite[Theorem~C]{M}. Our list also has the same distributions as
the list of~\cite[Tables~2 and~3]{M} for $A_8$, for the orders of the groups of monomial and semilinear maps, and for
self-conjugacy. We use
none of these results.

For the codes of Proposition~\ref{prop:h24} we have $A_{10}(\widetilde{\cC})=18216-8A_8(\widetilde{\cC})$ by~\cite[Theorem~13]{MOSW}, so $g_{24}\otimes\F_4$ is
the only one without words of weight $10$. A code and its conjugate have the same supports, so one code of each
conjugate pair suffices. We identified the conjugates through canonical keys under monomial maps. Conjugation is an
involution on the list with $46{,}701$ fixed points. This leaves $13{,}485{,}816$ codes up to monomial equivalence
and conjugation.

\subsection{Golay codes on the coordinates of $\widetilde{\cC}$}\label{sec:order3golay}

Instead of the bijection $\rho$, we look for the code $\rho^{-1}(g_{24})$ on the coordinates of $\widetilde{\cC}$. Let $\Omega$ be the set of coordinates of $\widetilde{\cC}$. We call a
doubly-even $[24,12,8]$ code on $\Omega$ a \emph{Golay code on $\Omega$}. The image of $g_{24}$ under $\rho^{-1}$ is
such a code, and every such code arises in this way~\cite{HP}. There are $24!/|M_{24}|\approx2.5\cdot10^{15}$ of them.
Conditions (a)--(c) of Lemma~\ref{lem:gluing3} say three things about the Golay code $\rho^{-1}(g_{24})$. No octad of
it meets the support of a word of weight $8$ of $\widetilde{\cC}$ in $7$ or $8$ points. No octad of it lies in the support of a word
of weight $10$. No support of a word of weight $12$ is a dodecad of it. We call an $8$-subset of $\Omega$
\emph{allowed} if it satisfies the first two conditions.

We build the Golay code as a chain of subcodes. The following lemma shows how to choose the next octad of the chain.

\begin{lemma}\label{lem:golaychain}
Let $\Omega$ be a set of $24$ points, let $\cCG$ be a Golay code on $\Omega$, and let $\cC'\ne\cCG$ be a subcode of $\cCG$ that
contains $\one_\Omega$. Then some $5$-subset of $\Omega$ lies in no word of weight $8$ of $\cC'$. For such a $5$-set $P$,
the octad of $\cCG$ through $P$ is not in $\cC'$.
\end{lemma}

\begin{proof}
The octads of $\cCG$ form a Steiner system $S(5,8,24)$~\cite{HP}. Suppose that every $5$-subset of $\Omega$ lies in a
word of weight $8$ of $\cC'$. These words are octads of $\cCG$. Each of them contains $56$ five-sets, and each five-set lies
in only one octad of $\cCG$. So the octads in $\cC'$ cover the $42504$ five-sets, $56$ at a time and without overlap. Hence $\cC'$
contains all $759$ octads. The octads span $\cCG$. Indeed, let $w\in\cCG$ have weight more than $8$. The octad through five points of $\supp w$
meets $w$ in an even number of points, hence in at least $6$, so adding it to $w$ lowers the weight. So $\cC'=\cCG$, a
contradiction. For the second statement,
the octad of $\cCG$ through $P$ is a word of weight $8$ containing $P$, so it is not in $\cC'$ by the choice of $P$.
\end{proof}

Fix a rule that chooses, for every subcode $\cC'$ as in Lemma~\ref{lem:golaychain}, a $5$-set $P(\cC')$ in no word of
weight $8$ of $\cC'$. For a Golay code $\cCG$ on $\Omega$ we put $\cCG^{(1)}=\{0,\one_\Omega\}$ and $\cCG^{(k+1)}=\cCG^{(k)}+\langle
X_k\rangle$, where $X_k$ is the octad of $\cCG$ through $P(\cCG^{(k)})$. By Lemma~\ref{lem:golaychain}, $X_k\notin\cCG^{(k)}$ as
long as $\cCG^{(k)}\ne\cCG$. Hence $\dim\cCG^{(k)}=k$ and $\cCG^{(12)}=\cCG$. The octads $X_1,\dots,X_{11}$ are determined by $\cCG$.

The search runs through the sequences in which each $X_k$ is an $8$-set that contains $P(\cCG^{(k)})$ and has the following property.
The words of the coset $X_k+\cCG^{(k)}$ have weights $8$, $12$ or $16$. Its words of weight $8$ and the complements of its words of
weight $16$ are allowed. For such a sequence, $X_k\notin\cCG^{(k)}$ for every $k$, since $P(\cCG^{(k)})$ lies in $X_k$ but in no
word of weight $8$ of $\cCG^{(k)}$. So $\cCG^{(12)}$ is a doubly-even $[24,12,8]$ code, hence a Golay code. Since a Golay code has
only one octad through a given $5$-set, the sequence is the one determined by $\cCG^{(12)}$. So, without isomorph rejection, the search reaches every
Golay code on $\Omega$ whose octads are all allowed. It reaches each of them exactly once, and it reaches nothing else.
Condition (c) is tested at the end. If a node $\cC'$ of the search with $\dim\cC'<12$ had every $5$-set inside one of its words of
weight $8$, then no Golay code would contain $\cC'$ by Lemma~\ref{lem:golaychain}, and the branch would end. This did not
occur.

The search, run for every code $\widetilde{\cC}$ of Section~\ref{sec:h24}, gives the following theorem.

\begin{theorem}\label{thm:order3}
Let $\widetilde{\cC}$ be a Hermitian self-dual $[24,12,8]$ code over $\F_4$ that is not monomially equivalent to
$g_{24}\otimes\F_4$. Then no Golay code on the coordinates of $\widetilde{\cC}$ satisfies conditions (a) and (b) of
Lemma~\ref{lem:gluing3}. On the coordinates of $g_{24}\otimes\F_4$ exactly $40{,}320$ Golay codes satisfy (a)
and (b), and none of them satisfies (c). Hence a doubly-even self-dual $[72,36,16]$ code has no automorphism of
order $3$.
\end{theorem}

\begin{proof}
A Golay code on the coordinates of $\widetilde{\cC}$ satisfies (a) and (b) exactly when all its octads are allowed. By the argument
after Lemma~\ref{lem:golaychain}, the search finds each such Golay code exactly once. Monomial maps carry the
tests (a)--(c) over, and conjugation does not change supports (Section~\ref{sec:order3red}). So only the class of $\widetilde{\cC}$
up to monomial equivalence and conjugation matters. The code $g_{24}\otimes\F_4$ has a binary generator matrix, so
conjugation fixes it. Hence the first two statements follow from the
outcome of the search for the $13{,}485{,}816$ codes of Section~\ref{sec:h24} (Section~\ref{sec:result3}).

Now let $\cC$ be a doubly-even self-dual $[72,36,16]$ code with an automorphism of order $3$. By the reduction of
Section~\ref{sec:order3red} and Lemma~\ref{lem:gluing3}, there are a Hermitian self-dual $[24,12,8]$ code $\widetilde{\cC}$ over
$\F_4$ and a Golay code on its coordinates that satisfy (a)--(c). This contradicts the first two statements. Hence
$\cC$ has no automorphism of order $3$.
\end{proof}

Yorgov announced in a conference abstract that, for an automorphism of order $3$, the code $\widetilde{\cC}$ has no generator matrix
with entries in $\F_2$~\cite{Yor16}. This statement excludes $\widetilde{\cC}=g_{24}\otimes\F_4$.

\begin{remark}\label{rem:S3}
The code $g_{24}\otimes\F_4$ can also be excluded without a search, as observed in~\cite[Remark~3.2]{M}. We may take
$\widetilde{\cC}=\{a+\omega b: a,b\in\cCG\}$ for a Golay code $\cCG$ on the coordinates of $\widetilde{\cC}$. On each cycle, $\psi(1)$ and
$\psi(\omega)$ are the complements of two of its points. Let $\tau$ exchange these two points on every cycle. Then
$\tau$ fixes $(1,1,1)$ and exchanges $\psi(1)$ and $\psi(\omega)$. So it maps the word belonging to $g$ and
$a+\omega b$ to the word belonging to $g$ and $b+\omega a$. Hence $\tau$ is an automorphism of $\cC(\widetilde{\cC},\rho)$ of
order $2$ with $24$ fixed points, which is impossible for minimum weight $16$ by~\cite{Bou}. Moreover
$\tau\sigma\tau=\sigma^{-1}$ for the rotation $\sigma$ of all cycles. So $\tau$ and $\sigma$ generate a group $S_3$,
which is excluded by~\cite[Theorem~2]{BDN}. This is the argument of~\cite{M}. Theorem~\ref{thm:order3} does not use
this remark.
\end{remark}

\subsection{The search, its checks and its result}\label{sec:result3}

The search of Section~\ref{sec:order3golay} is carried out by a program that reads a generator matrix of $\widetilde{\cC}$ and
runs through the $4^{12}$ words of $\widetilde{\cC}$. In a table over the
$2^{24}$ subsets of the coordinates, it marks the $8$-sets that are not allowed. In a second table, it marks the supports of weight $12$. The rule is $P(\cC')=Q\cup\{p\}$, where $Q$ is a $4$-set and $p$ is the first point, in a fixed order,
that lies neither in $Q$ nor in an octad of $\cC'$ containing $Q$. For $\cC'=\cCG^{(1)},\dots,\cCG^{(4)}$ the set $Q$ is a fixed $4$-set
$T_1$, so that $\cCG^{(5)}$ is the code of the sextet of $T_1$. From $\cCG^{(5)}$ on, $Q$ is the first $4$-set, in a fixed order,
that has two points in each of two tetrads of this sextet and admits such a point $p$. If there is none, $Q$ is the first
$4$-set of $\Omega$, in a fixed order, that admits one. For a Golay code, the second case occurs exactly at $\cCG^{(11)}$. Indeed, the
octads through $4$-sets with two points in each of two tetrads meet every tetrad in an even number of points, and the words of $\cCG$ with this
property form a subcode of dimension $11$. The order of the points used for the first octad depends only on
$\widetilde{\cC}$. Later orders also depend on the first octad, which is determined by $\cCG$. So every choice is determined by $\cCG$,
and the argument after Lemma~\ref{lem:golaychain} applies unchanged.

After the first octad is chosen, the tests of the next steps become lookups in tables over the $2^{16}$ subsets of the
$16$ points outside it. Three nested loops over tetrads then complete the sextet. As soon as four tetrads are known, we
test a necessary condition. The octads of a Golay code that meet each of these four tetrads in two points lie in three
cosets of the sextet code, eight in each. These cosets correspond to the three nonzero words of the hexacode that
vanish on the other two columns. We require that for some choice of these cosets all $24$ octads are allowed. The steps from $\cCG^{(5)}$ to
$\cCG^{(7)}$ are taken together. The first $4$-set $Q_0$ of the rule has two points in each of the two tetrads of the first octad. Besides the first
octad, $Q_0$ lies in four octads of $\cCG$. They lie two by two in two cosets of $\cCG^{(5)}$. The octads of these cosets meet
complementary pairs of the four tetrads outside the first octad, and $\cCG^{(7)}$ is spanned by $\cCG^{(5)}$ and the two cosets. We try every pair of such cosets whose $16$ octads,
and the $8$ octads of their sum, are allowed. From $\cCG^{(7)}$ on, the steps are taken one at a time with the tables over the
$2^{24}$ subsets. A Golay code is still reached exactly once.

We ran the program on the $13{,}485{,}816$ codes in $6{,}742$ blocks of $2000$ and one block of $1816$, with ten
processes on an Apple M4 Max, from 19 to 28 November 2026. The run took $2{,}246$ core-hours. The search has
$5.91\cdot10^{13}$ nodes with four tetrads of the sextet fixed and $3.56\cdot10^{13}$ complete sextets, of which
$2.28\cdot10^{10}$ pass their tests. It found $40{,}320$ Golay codes satisfying (a) and (b), all for
$g_{24}\otimes\F_4$, and none of them satisfies (c). No search was aborted, and every code of the list occurs exactly
once in the output.

We checked the program and its result in three ways.
\begin{itemize}[nosep]
\item For $g_{24}\otimes\F_4$ we compared the result with an earlier search of ours, by a different method. By the
  $5$-transitivity of $M_{24}$, that search fixes the images of five coordinates of $\widetilde{\cC}$. For the image of a sixth
  coordinate it takes one representative of each of the two orbits, of sizes $3$ and $16$, of the stabiliser of these
  five points. Then it places the other coordinates one at a time. A Golay code on the coordinates corresponds to $16$
  leaves of that search if the sixth coordinate lies in the octad of the code through these five coordinates, and to
  $3$ leaves otherwise. Of the $40{,}320$
  codes, $5760$ are of the first kind, and $16\cdot5760+3\cdot34{,}560=195{,}840$ is exactly the number of leaves of
  that search.
\item For each of $500$ codes $\widetilde{\cC}$, we planted four random Golay codes by removing their octads from the table of
  forbidden $8$-sets and their dodecads from the table of supports of weight $12$. In every case the program found
  exactly four Golay codes satisfying (a)--(c), namely these.
\item A second program was written from the statement of the problem only, without access to the first. It chooses a
  $5$-set $P$ by a fail-first rule and tries every allowed $8$-set $O\supset P$ as the octad through $P$. It
  enumerates the $30$ octads disjoint from $O$ as the affine hyperplanes of a structure of $AG(4,2)$ on the $16$
  points outside $O$. It then completes the code by a search on the eight points of $O$. For $g_{24}\otimes\F_4$ it
  finds $40{,}320$ Golay codes satisfying (a) and (b), none of which satisfies (c). It also finds the planted codes in
  $300$ instances, with one to six planted codes each. For $3{,}459{,}816$
  codes of the list, about a quarter of it, it was run on the other code of the conjugate pair. We stopped there, since a complete repetition was not needed. For each of these
  codes, the second program gives for the other code of the pair the same numbers as the first program gives for the code itself. Of these codes, $9{,}367$ are
  self-conjugate, so for them the two programs were compared on the same code.
\end{itemize}

\begin{remark}[Relation to~\cite{T} and~\cite{M}]\label{rem:T3}
Theorem~\ref{thm:order3} contains~\cite[Theorem~B]{T} and~\cite[Theorem~A]{M}. The main searches there place the
points of the Golay code one at a time ($4.4\cdot10^{14}$ partial placements in~\cite{T}, $3.35\cdot10^{14}$ search
nodes in~\cite{M}). Tomar also checks this result by a program that builds the Golay code from octads and
sextets~\cite[\S7]{T}. These programs test the octads and the dodecads, that is, all three conditions, during the
search. Our search tests condition (c) only at the end. This is why it also gives the first two statements of
Theorem~\ref{thm:order3}. The list of codes $\widetilde{\cC}$ in~\cite{M} comes from a classification of its own. Our computation
shares no program with those of~\cite{T} and~\cite{M}.
\end{remark}

\section{Proof of Theorem~\ref{thm:main} and concluding remarks}\label{sec:proof}

Theorem~\ref{thm:main} follows from Theorems~\ref{thm:order5}, \ref{thm:klein} and~\ref{thm:order3} together with a
result of Borello.

\begin{proof}[Proof of Theorem~\ref{thm:main}]
Let $\cC$ be a binary self-dual $[72,36,16]$ code. By~\cite[Theorem~5]{Ra}, $\cC$ is doubly even. By
Theorems~\ref{thm:order3} and~\ref{thm:order5}, $\cC$ has
no automorphism of order $3$ or $5$. By Theorem~\ref{thm:klein}, $\Aut(\cC)$ contains no Klein four group.
By~\cite[Theorem~6.3]{Bor}, $\Aut(\cC)$ is trivial or isomorphic to $C_2$, $C_3$, $C_5$ or $C_2\times C_2$. Theorems~\ref{thm:order3},
\ref{thm:order5} and~\ref{thm:klein} exclude $C_3$, $C_5$ and $C_2\times C_2$. Hence $|\Aut(\cC)|\le2$.
\end{proof}

In this paper, we proved that a self-dual $[72,36,16]$ code $\cC$ has no automorphism of order $3$ or $5$ and that
$\Aut(\cC)$ contains no Klein four group. By~\cite[Theorem~6.3]{Bor}, it follows that $\Aut(\cC)$ is trivial or of order $2$. We reduced each case to a
finite problem and solved it by a computer search. We checked each search in several ways. Among the checks, a second
program written separately repeats the search in full for the Klein four group and on a part of the input for orders
$5$ and $3$.

Two of the results say more than the exclusions. For order $5$, the $607{,}604$ forced residual codes with an automorphism of
type $5$-$(11,1)$ are far from satisfying Proposition~\ref{prop:clique}. None of their graphs $\Gamma(\cC_S)$ has more
than $495$ edges or contains a $15$-clique, while $T(16)$ has $1680$ edges. For order $3$, conditions (a) and (b) of Lemma~\ref{lem:gluing3} already exclude every code
$\widetilde{\cC}$ except $g_{24}\otimes\F_4$, up to monomial equivalence. So condition (c), on the dodecads, is needed for one code only. As McGuire
observed~\cite[Remark~3.2]{M}, this code can also be excluded without a search (Remark~\ref{rem:S3}).

Two cases remain. Suppose that $\Aut(\cC)$ has order $2$. By Lemma~\ref{lem:invinvol} and~\cite[Theorem~5]{Ra},
$\cC$ is equivalent to $\cC(\beta)$ for a form $\beta$ on a self-dual $[36,18,8]$ code $\cC_{36}$, and there are $41$ such
codes~\cite{AMG}. Tomar~\cite[Theorem~D]{T} announces that this case does not occur,
by an exhaustive search over the forms on each of the $41$ codes. We do not use that search here. The method of
Section~\ref{sec:redklein} rests on the second involution of the Klein four group. This second involution makes $\beta$ invariant under
the involution $\bt$ of $\cC_{36}$. Lemma~\ref{lem:rows} then reduces the conditions on $\beta$ to conditions on the vectors
$Ma$ for a symmetric matrix $M$ of size at most $11$. For a single involution, $\beta$ need not be invariant under any involution
of $\cC_{36}$. If $\Aut(\cC)$ is trivial, the weight enumerator of $\cC_S$ and the graph condition of
Sections~\ref{sec:enumeratorR} and~\ref{sec:frame} still apply. But our enumeration of residual codes uses an
automorphism of order $5$, and the other two searches also start from an automorphism. The question of Sloane~\cite{Sl} whether $\cC$ exists remains open.

As future work, it will be interesting to treat a single involution without running through all forms on each of
the $41$ codes. It will also be interesting to use the conditions of Sections~\ref{sec:enumeratorR}
and~\ref{sec:frame}, which need no automorphism, when $\Aut(\cC)$ is trivial.

\section*{Data availability}
The repository \url{https://github.com/LeGenAI/selfdual72-automorphisms} holds the programs of
Sections~\ref{sec:order5part}--\ref{sec:order3} that were kept, the outputs recorded when they were run, and scripts
that recompute the numbers stated in this paper from these outputs. Its README files map each computational statement
of this paper to a program and its recorded output, and they list the programs and outputs that were not kept. The
larger files that these scripts read, among them the list of the codes of Proposition~\ref{prop:h24}, are deposited
at \url{https://doi.org/10.5281/zenodo.24892291}, together with a copy of the repository.

\section*{Use of Generative-AI tools declaration}
The authors declare they have used Artificial Intelligence (AI) tools in the creation of this article. AI tools used:
Claude (Anthropic) and Codex (OpenAI). The tools were used to help draft parts of the text and proofs, and to
write and run the search programs and the second programs used for the checks. All mathematical content was verified
by the authors, who take full responsibility for it.

\section*{Acknowledgments}
This research (J.-L. Kim) was supported in part by the BK21 FOUR (Fostering Outstanding Universities for Research)
funded by the Ministry of Education (MOE, Korea), National Research Foundation of Korea (NRF) under Grant
No.~4120240415042, Basic Science Research Program through the National Research Foundation of Korea (NRF) funded by
the Ministry of Science and ICT under Grant No.~RS-2025-24534992 and Global-Learning \& Academic research institution
for Master's~$\cdot$~PhD students, and Postdocs (LAMP) Program of the National Research Foundation of Korea (NRF)
grant funded by the Ministry of Education (No.~RS-2024-00441954).


{\small
\begin{thebibliography}{99}
\bibitem{AMG} C. Aguilar Melchor and P. Gaborit, On the classification of extremal $[36,18,8]$ binary self-dual
codes, IEEE Trans. Inform. Theory 54 (2008), no.~10, 4743--4750.
\bibitem{BBDNS} A. Bonnecaze, A. D. Bracco, S. T. Dougherty, L. R. Nochefranca and P. Sol\'e, Cubic self-dual binary
codes, IEEE Trans. Inform. Theory 49 (2003), no.~9, 2253--2259.
\bibitem{Bor6} M. Borello, The automorphism group of a self-dual $[72,36,16]$ binary code does not contain elements of
order $6$, IEEE Trans. Inform. Theory 58 (2012), no.~12, 7240--7245.
\bibitem{Bor} M. Borello, On automorphism groups of binary linear codes, in: Topics in Finite Fields, Contemp. Math.
632, Amer. Math. Soc., Providence, RI, 2015, pp.~29--41; arXiv:1311.3868.
\bibitem{BorE8} M. Borello, The automorphism group of a self-dual $[72,36,16]$ code is not an elementary abelian
group of order $8$, Finite Fields Appl. 25 (2014), 1--7; arXiv:1304.7162.
\bibitem{BDN} M. Borello, F. Dalla Volta and G. Nebe, The automorphism group of a self-dual $[72,36,16]$ code does
not contain $S_3$, $A_4$ or $D_8$, Adv. Math. Commun. 7 (2013), no.~4, 503--510; arXiv:1303.4899.
\bibitem{Bou} S. Bouyuklieva, On the automorphisms of order $2$ with fixed points for the extremal self-dual codes of
length $24m$, Des. Codes Cryptogr. 25 (2002), no.~1, 5--13.
\bibitem{Bou3} S. Bouyuklieva, On the automorphism group of a doubly-even $(72,36,16)$ code, IEEE Trans. Inform.
Theory 50 (2004), no.~3, 544--547.
\bibitem{BOW} S. Bouyuklieva, E. A. O'Brien and W. Willems, The automorphism group of a binary self-dual doubly even
$[72,36,16]$ code is solvable, IEEE Trans. Inform. Theory 52 (2006), no.~9, 4244--4248.
\bibitem{CP} J. H. Conway and V. Pless, On primes dividing the group order of a doubly-even $(72,36,16)$ code and the
group order of a quaternary $(24,12,10)$ code, Discrete Math. 38 (1982), no.~2--3, 143--156.
\bibitem{FN} T. Feulner and G. Nebe, The automorphism group of an extremal $[72,36,16]$ code does not contain $Z_7$,
$Z_3\times Z_3$, or $D_{10}$, IEEE Trans. Inform. Theory 58 (2012), no.~11, 6916--6924.
\bibitem{HM} M. Harada and A. Munemasa, Classification of quaternary Hermitian self-dual codes of length $20$, IEEE
Trans. Inform. Theory 57 (2011), no.~6, 3758--3762.
\bibitem{HLTP} S. K. Houghten, C. W. H. Lam, L. H. Thiel and J. A. Parker, The extended quadratic residue code is the
only $(48,24,12)$ self-dual doubly-even code, IEEE Trans. Inform. Theory 49 (2003), no.~1, 53--59.
\bibitem{H} W. C. Huffman, Automorphisms of codes with applications to extremal doubly even codes of length 48,
IEEE Trans. Inform. Theory 28 (1982), no.~3, 511--521.
\bibitem{HP} W. C. Huffman and V. Pless, Fundamentals of Error-Correcting Codes, Cambridge University Press, 2003.
\bibitem{HY} W. C. Huffman and V. Yorgov, A $[72,36,16]$ doubly even code does not have an automorphism of order $11$,
IEEE Trans. Inform. Theory 33 (1987), no.~5, 749--752.
\bibitem{LP} C. W. H. Lam and V. Pless, There is no $(24,12,10)$ self-dual quaternary code, IEEE Trans. Inform.
Theory 36 (1990), no.~5, 1153--1156.
\bibitem{MOSW} F. J. MacWilliams, A. M. Odlyzko, N. J. A. Sloane and H. N. Ward, Self-dual codes over $GF(4)$,
J. Combin. Theory Ser. A 25 (1978), no.~3, 288--318.
\bibitem{MS} C. L. Mallows and N. J. A. Sloane, An upper bound for self-dual codes, Inform. Control 22 (1973), no.~2,
188--200.
\bibitem{M} G. McGuire, There does not exist a binary doubly-even self-dual $[72,36,16]$ code with an automorphism of
order $3$, preprint, December 2026, \url{https://hexagonmath.org/2612.00471v1}. The theorem, remark and table numbers
cited are those of version~1.
\bibitem{McK} B. D. McKay and A. Piperno, Practical graph isomorphism, II, J. Symbolic Comput. 60 (2014), 94--112.
\bibitem{N} G. Nebe, An extremal $[72,36,16]$ binary code has no automorphism group containing $Z_2\times Z_4$, $Q_8$,
or $Z_{10}$, Finite Fields Appl. 18 (2012), no.~3, 563--566; arXiv:1109.1680.
\bibitem{OW} E. A. O'Brien and W. Willems, On the automorphism group of a binary self-dual doubly even $[72,36,16]$
code, IEEE Trans. Inform. Theory 57 (2011), no.~7, 4445--4451.
\bibitem{Pl} V. Pless, $23$ does not divide the order of the group of a $(72,36,16)$ doubly even code, IEEE Trans.
Inform. Theory 28 (1982), no.~1, 113--117.
\bibitem{PS} V. Pless and N. J. A. Sloane, On the classification and enumeration of self-dual codes, J. Combin. Theory
Ser. A 18 (1975), no.~3, 313--335.
\bibitem{PT} V. Pless and J. G. Thompson, $17$ does not divide the order of the group of a $(72,36,16)$ doubly even
code, IEEE Trans. Inform. Theory 28 (1982), no.~3, 537--541.
\bibitem{Ra} E. M. Rains, Shadow bounds for self-dual codes, IEEE Trans. Inform. Theory 44 (1998), no.~1,
134--139.
\bibitem{Sl} N. J. A. Sloane, Is there a $(72,36)$ $d=16$ self-dual code?, IEEE Trans. Inform. Theory 19 (1973), no.~2, 251.
\bibitem{T} T. S. Tomar, The automorphism group of an extremal $[72,36,16]$ code is trivial, preprint, November 2026,
\url{https://hexagonmath.org/pdf/2611.00380v1}; also doi:10.5281/zenodo.23789973. The theorem, section and table
numbers cited are those of version~1.
\bibitem{Yan} N. Yankov, A putative doubly even $[72,36,16]$ code does not have an automorphism of order $9$, IEEE
Trans. Inform. Theory 58 (2012), no.~1, 159--163.
\bibitem{Yor06} V. Yorgov, On the automorphism group of a putative code, IEEE Trans. Inform. Theory 52 (2006),
no.~4, 1724--1726.
\bibitem{Yor16} V. Yorgov, On automorphisms of order three of a putative $[72,36,16]$ binary self-dual code, abstract,
30th Midwestern Conference on Combinatorics and Combinatorial Computing (MCCCC30), Illinois State University,
Normal, IL, 14--16 October 2016, \url{https://about.illinoisstate.edu/MCCCC30/files/2019/11/Yorgov.pdf}.
\bibitem{YY} V. Yorgov and D. Yorgov, The automorphism group of a self-dual $[72,36,16]$ code does not contain $Z_4$,
IEEE Trans. Inform. Theory 60 (2014), no.~6, 3302--3307; arXiv:1310.2570.
\end{thebibliography}
}
\end{document}